\documentclass{aa}

\usepackage{graphicx}
\usepackage{amsmath}
\usepackage{txfonts}
\usepackage[colorlinks=true,linkcolor=blue,citecolor=blue,urlcolor=blue]{hyperref}

\newcommand{\lat}{\textit{Fermi}-LAT}
\newcommand{\sfive}{S5\,1044$+$71}
\newcommand{\sfour}{S4\,1144$+$40}
\newcommand{\pgs}{PG\,1553$+$113}
\newcommand{\pkstwo}{PKS\,2155$-$304}
\newcommand{\Ffree}{F_{\rm free}}
\newcommand{\Ffix}{F_{\rm fixed}}

\newcommand{\vPFive}{3.16}
\newcommand{\vPerrFive}{0.44}
\newcommand{\vAfracFive}{0.55}
\newcommand{\vNFive}{188}
\newcommand{\vchiGFive}{3.41}
\newcommand{\vxsGFive}{1.4}
\newcommand{\vpchiGFive}{1\times10^{-50}}
\newcommand{\vrhoFreeFive}{-0.23}
\newcommand{\vpFreeFive}{=0.021}
\newcommand{\vrhoFixedFive}{-0.37}
\newcommand{\vpFixedFive}{=0.0002}
\newcommand{\vrhoTSFive}{-0.40}
\newcommand{\vbetaFreeFive}{-0.050}
\newcommand{\vebetaFreeFive}{0.022}
\newcommand{\vdGpredFreeFive}{-0.05}
\newcommand{\vedGpredFreeFive}{0.03}
\newcommand{\vdlnFFreeFive}{1.06}
\newcommand{\vrhoPeakFreeFive}{-0.37}
\newcommand{\vciPeakFreeFive}{[-0.63, -0.15]}
\newcommand{\vrhoTroughFreeFive}{-0.16}
\newcommand{\vciTroughFreeFive}{[-0.41, 0.07]}
\newcommand{\vbetaFixedFive}{-0.078}
\newcommand{\vebetaFixedFive}{0.017}
\newcommand{\vdGpredFixedFive}{-0.09}
\newcommand{\vedGpredFixedFive}{0.03}
\newcommand{\vdGresFixedFive}{-0.01}
\newcommand{\vdlnFFixedFive}{1.14}
\newcommand{\vrhoPeakFixedFive}{-0.47}
\newcommand{\vciPeakFixedFive}{[-0.70, -0.27]}
\newcommand{\vrhoTroughFixedFive}{-0.32}
\newcommand{\vciTroughFixedFive}{[-0.53, -0.12]}
\newcommand{\vgPeakFive}{2.18}
\newcommand{\vegPeakFive}{0.01}
\newcommand{\vgTroughFive}{2.29}
\newcommand{\vegTroughFive}{0.02}
\newcommand{\vdGFive}{-0.11}
\newcommand{\vedGFive}{0.03}
\newcommand{\vpdGFive}{=0.011}
\newcommand{\vAharmFive}{0.09}
\newcommand{\vpharmFive}{=0.031}
\newcommand{\vphsoftFive}{0.57}
\newcommand{\vrhophiFive}{0.08}
\newcommand{\vdGminFive}{-0.11}
\newcommand{\vdGmaxFive}{-0.09}
\newcommand{\vdGPminFive}{-0.13}
\newcommand{\vdGPmaxFive}{-0.06}
\newcommand{\vdGLloFive}{-0.11}
\newcommand{\vdGLhiFive}{-0.10}
\newcommand{\vFratioFive}{3.21}
\newcommand{\vmeanGFive}{2.30}
\newcommand{\vPFour}{3.18}
\newcommand{\vPerrFour}{0.34}
\newcommand{\vAfracFour}{0.39}
\newcommand{\vNFour}{198}
\newcommand{\vchiGFour}{1.57}
\newcommand{\vxsGFour}{0.8}
\newcommand{\vpchiGFour}{6\times10^{-7}}
\newcommand{\vrhoFreeFour}{-0.12}
\newcommand{\vpFreeFour}{=0.16}
\newcommand{\vrhoFixedFour}{-0.35}
\newcommand{\vpFixedFour}{<2\times10^{-4}}
\newcommand{\vrhoTSFour}{-0.42}
\newcommand{\vbetaFreeFour}{-0.047}
\newcommand{\vebetaFreeFour}{0.028}
\newcommand{\vdGpredFreeFour}{-0.03}
\newcommand{\vedGpredFreeFour}{0.02}
\newcommand{\vrhoPeakFreeFour}{-0.19}
\newcommand{\vrhoTroughFreeFour}{0.07}
\newcommand{\vbetaFixedFour}{-0.126}
\newcommand{\vebetaFixedFour}{0.025}
\newcommand{\vdGpredFixedFour}{-0.07}
\newcommand{\vedGpredFixedFour}{0.02}
\newcommand{\vdGresFixedFour}{0.02}
\newcommand{\vrhoPeakFixedFour}{-0.34}
\newcommand{\vrhoTroughFixedFour}{-0.18}
\newcommand{\vdGFour}{-0.08}
\newcommand{\vedGFour}{0.04}
\newcommand{\vpdGFour}{=0.077}
\newcommand{\vAharmFour}{0.06}
\newcommand{\vpharmFour}{=0.18}
\newcommand{\vpksFour}{=0.018}
\newcommand{\vdGPminFour}{-0.10}
\newcommand{\vdGPmaxFour}{0.04}
\newcommand{\vrhoFreeWeeklyFour}{0.00}
\newcommand{\vrhoFixedWeeklyFour}{-0.38}
\newcommand{\vrhoTSWeeklyFour}{-0.52}
\newcommand{\vsimNzerodGFive}{0.00}
\newcommand{\vsimNzerosdFive}{0.02}
\newcommand{\vsimNtwodGFive}{-0.01}
\newcommand{\vsimNtwosdFive}{0.04}
\newcommand{\vsimNtwopFive}{=0.010}
\newcommand{\vsimNtworesFive}{0.09}
\newcommand{\vsimNtworessdFive}{0.03}
\newcommand{\vsimNtwopresFive}{=0.0006}
\newcommand{\vsimNtwopresLoFive}{0.00016}
\newcommand{\vsimNtwopresHiFive}{0.0012}
\newcommand{\vsimBqNthreebdGFive}{-0.14}
\newcommand{\vsimBqNthreebresFive}{-0.04}
\newcommand{\vsimBqNthreebressdFive}{0.02}
\newcommand{\vsimBqNthreeedGFive}{-0.10}
\newcommand{\vsimBqNthreeeresFive}{0.00}
\newcommand{\vsimBqNthreeeressdFive}{0.02}
\newcommand{\vsimNonedGFive}{-0.10}
\newcommand{\vsimNonesdFive}{0.02}
\newcommand{\vsimNonepFive}{=0.28}
\newcommand{\vsimNoneresFive}{0.00}
\newcommand{\vsimNoneressdFive}{0.02}
\newcommand{\vsimNonepresFive}{=0.31}
\newcommand{\vsimNtwowlsresFive}{0.12}
\newcommand{\vsimNtwowlspFive}{<2\times10^{-4}}
\newcommand{\vsimNtwoquadresFive}{0.10}
\newcommand{\vsimNtwoquadpFive}{=0.0004}
\newcommand{\vsimNonewlsresFive}{0.00}
\newcommand{\vrelOlsFive}{-0.01}
\newcommand{\verelOlsFive}{0.03}
\newcommand{\vrelWlsFive}{+0.03}
\newcommand{\verelWlsFive}{0.03}
\newcommand{\vrelTroughFive}{+0.03}
\newcommand{\verelTroughFive}{0.07}
\newcommand{\vrelQuadFive}{0.00}
\newcommand{\verelQuadFive}{0.03}
\newcommand{\vrelLocoFive}{-0.02}
\newcommand{\verelLocoFive}{0.04}
\newcommand{\vmodAlphaFive}{0.81}
\newcommand{\vmodSdFive}{0.69}
\newcommand{\vephMinFive}{-0.12}
\newcommand{\vephMaxFive}{-0.11}
\newcommand{\vcvAFive}{-0.07}
\newcommand{\vcvBFive}{-0.15}
\newcommand{\vcvShiftFive}{0.02}
\newcommand{\vtauGFive}{2.8}
\newcommand{\vtauFFive}{8.0}
\newcommand{\vpkMinFive}{0.0004}
\newcommand{\vpkMaxFive}{0.012}
\newcommand{\vekMinFive}{0.03}
\newcommand{\vekMaxFive}{0.04}
\newcommand{\vkeptTrFive}{79}
\newcommand{\vbinsTrFive}{107}
\newcommand{\vbinsPkFive}{109}
\newcommand{\vrelMaxFive}{-0.11}
\newcommand{\vrelNallFive}{212}
\newcommand{\vwPoorFive}{2}
\newcommand{\vnNbFive}{11}
\newcommand{\vnbNearSepFive}{0.9}
\newcommand{\vnbNearNameFive}{4FGL~J1047.7$+$7238}
\newcommand{\vnbNearRatioFive}{0.14}
\newcommand{\vnbBrightNameFive}{4FGL~J0958.7$+$6534}
\newcommand{\vnbBrightSepFive}{7.6}
\newcommand{\vnbBrightRatioFive}{0.71}
\newcommand{\vnbRhoMaxFive}{0.32}
\newcommand{\vnbdGMinFive}{-0.16}
\newcommand{\vnbdGMaxFive}{-0.09}
\newcommand{\vdrfourBFive}{0.086}
\newcommand{\vedrfourBFive}{0.006}
\newcommand{\vcurvPredKunMinFive}{-0.04}
\newcommand{\vcurvPredKunMaxFive}{-0.06}
\newcommand{\vcurvPredMinFive}{-0.03}
\newcommand{\vcurvPredMaxFive}{-0.05}
\newcommand{\vbReqMinFive}{0.20}
\newcommand{\vbReqMaxFive}{0.32}
\newcommand{\vFratioFixedFive}{3.50}
\newcommand{\vdratioMinFive}{1.19}
\newcommand{\vdratioMaxFive}{1.34}
\newcommand{\vsimNtwopresFour}{=0.049}
\newcommand{\vsimNonepresFour}{=0.90}
\newcommand{\verelOlsFour}{0.03}
\newcommand{\vtauGFour}{2.4}
\newcommand{\vdGunwFour}{-0.05}
\newcommand{\vsimNthreebpresFiveNum}{0.011}
\newcommand{\vsimNthreeepresFiveNum}{0.0063}
\newcommand{\vsimKunNthreebpresFiveNum}{0.018}
\newcommand{\vsimKunNthreeepresFiveNum}{0.0077}
\newcommand{\vsimBqNthreebpresFiveNum}{0.94}
\newcommand{\vsimBqNthreeepresFiveNum}{0.27}
\newcommand{\vsimNthreebpresFourNum}{0.11}
\newcommand{\vsimNthreeepresFourNum}{0.078}
\newcommand{\vvarNtwoResMin}{0.08}
\newcommand{\vvarNtwoResMax}{0.09}
\newcommand{\vvarNtwoPMax}{0.009}
\newcommand{\vBLpgsdG}{-0.01}
\newcommand{\vBLpgsedG}{0.02}
\newcommand{\vBLpgsp}{=0.60}
\newcommand{\vBLpksdG}{0.00}
\newcommand{\vBLpksedG}{0.01}
\newcommand{\vBLpksp}{=0.92}
\newcommand{\vBLdGmin}{-0.01}
\newcommand{\vBLdGmax}{+0.01}
\newcommand{\vwinaFive}{-0.13}
\newcommand{\vewinaFive}{0.03}
\newcommand{\vwinbFive}{-0.13}
\newcommand{\vewinbFive}{0.03}
\newcommand{\vwincFive}{-0.09}
\newcommand{\vewincFive}{0.04}
\newcommand{\vwindFive}{-0.07}
\newcommand{\vewindFive}{0.04}
\newcommand{\vwinResMinFive}{-0.05}
\newcommand{\vwinResMaxFive}{+0.03}
\newcommand{\vLPloFive}{3.07}
\newcommand{\vLdgloFive}{-0.11}
\newcommand{\veLdgloFive}{0.03}
\newcommand{\vLresloFive}{-0.01}
\newcommand{\veLresloFive}{0.03}
\newcommand{\vLLloFive}{65}
\newcommand{\vLPhiFive}{3.09}
\newcommand{\vLdghiFive}{-0.10}
\newcommand{\veLdghiFive}{0.03}
\newcommand{\vLreshiFive}{0.00}
\newcommand{\veLreshiFive}{0.03}
\newcommand{\vLLhiFive}{109}
\newcommand{\vdecRhoFive}{-0.42}
\newcommand{\vdecPFive}{<2\times10^{-4}}
\newcommand{\vdecBetaFive}{-0.086}
\newcommand{\vedecBetaFive}{0.016}
\newcommand{\vdecPredFive}{-0.10}
\newcommand{\vedecPredFive}{0.03}
\newcommand{\vdecResFive}{0.00}
\newcommand{\vedecResFive}{0.03}
\newcommand{\vdecRhoMinFive}{-0.35}
\newcommand{\vdecRhoMaxFive}{-0.46}
\newcommand{\vedlnFFreeFive}{0.19}
\newcommand{\vedlnFFixedFive}{0.21}
\newcommand{\veAharmFive}{0.03}
\newcommand{\veFratioFive}{0.59}
\newcommand{\veFratioFixedFive}{0.70}
\newcommand{\vsysdGMinFive}{-0.13}
\newcommand{\vsysdGMaxFive}{-0.06}
\newcommand{\vsysResMinFive}{-0.05}
\newcommand{\vsysResMaxFive}{+0.03}
\newcommand{\vsysEMinFive}{0.03}
\newcommand{\vsysEMaxFive}{0.05}
\newcommand{\vecvAFive}{0.04}
\newcommand{\vecvBFive}{0.06}
\newcommand{\veTSMaxFive}{0.03}
\newcommand{\veEphMinFive}{0.03}
\newcommand{\veEphMaxFive}{0.04}
\newcommand{\vePerMinFive}{0.03}
\newcommand{\vePerMaxFive}{0.05}
\newcommand{\vLPloFour}{3.17}
\newcommand{\vLdgloFour}{-0.07}
\newcommand{\veLdgloFour}{0.03}
\newcommand{\vLresloFour}{+0.02}
\newcommand{\veLresloFour}{0.03}
\newcommand{\vLPhiFour}{3.18}
\newcommand{\vLdghiFour}{-0.08}
\newcommand{\veLdghiFour}{0.04}
\newcommand{\vLreshiFour}{+0.02}
\newcommand{\veLreshiFour}{0.03}
\newcommand{\vdecRhoFour}{-0.40}
\newcommand{\vdecPredFour}{-0.08}
\newcommand{\vedecPredFour}{0.02}
\newcommand{\vdecResFour}{+0.03}
\newcommand{\vedecResFour}{0.03}
\newcommand{\vdecRhoMinFour}{-0.37}
\newcommand{\vdecRhoMaxFour}{-0.52}
\newcommand{\vdecRhoHalfFour}{-0.37}
\newcommand{\vdecPHalfFour}{<2\times10^{-4}}
\newcommand{\veAharmFour}{0.03}
\newcommand{\vsysdGMinFour}{-0.10}
\newcommand{\vsysdGMaxFour}{0.04}
\newcommand{\vePerMinFour}{0.03}
\newcommand{\vePerMaxFour}{0.04}
\newcommand{\veRelMinFive}{0.03}
\newcommand{\veRelMaxFive}{0.04}
\newcommand{\veNbMinFive}{0.03}
\newcommand{\veNbMaxFive}{0.06}
\newcommand{\vwContrastFive}{1.304}
\newcommand{\vwFittedFive}{-0.10}
\newcommand{\vcalDevFive}{0.002}
\newcommand{\vcalDevFour}{0.001}

\AtBeginDocument{\let\linenumbers\relax\nolinenumbers}
\begin{document}

\title{A harder gamma-ray spectrum at the maxima of a candidate
quasi-periodic oscillation in the quasar S5\,1044+71}

\author{{\'A}. Caldas Losada\inst{1}\email{acaldas@ucm.es}
   \and A. Dom{\'\i}nguez\inst{1,2}\corrauth{alberto.d@ucm.es}
   \and E. Madero\inst{1}\email{emadero@ucm.es}
   \and H. Jim{\'e}nez\inst{1}}

\institute{Department of EMFTEL, Universidad Complutense de Madrid,
  E-28040 Madrid, Spain
  \and Instituto de F{\'\i}sica de Part{\'\i}culas y del Cosmos (IPARCOS),
  Universidad Complutense de Madrid, E-28040 Madrid, Spain}

\date{Received ; accepted }

\titlerunning{A harder gamma-ray spectrum at the maxima of a candidate QPO}
\authorrunning{Caldas Losada et al.}

\abstract
{Phase-resolved spectroscopy of candidate quasi-periodic oscillations
(QPOs) in blazars can separate geometric from plasma-driven variability if the spectral response of the cycle is compared with that of the
stochastic variability. The BL~Lac objects \pgs\ and \pkstwo\ show no
significant spectral dependence on phase, and a geometric masking scenario proposed for
them predicts harder spectra at the flux maxima of flat-spectrum radio quasars
(FSRQs).}
{We test whether the gamma-ray spectra of the FSRQs \sfive\ and \sfour,
which show locally significant year-scale QPO candidates, vary with phase
beyond their stochastic variability.}
{We folded the photon index of 17.9\,yr of \lat\ Light Curve Repository
data in 30\,d bins on the candidate period, compared its weighted mean in the
maximum and minimum halves of the cycle, measured the flux--index relation with
several brightness variables, and simulated the phase test.}
{In both sources the photon index anticorrelates with the differential
flux at the catalog pivot energies ($\rho=\vdecRhoFive$ and $\vdecRhoFour$),
although intrinsic hardening remains tentative for \sfour. For \sfive\ the index is
harder in the maximum half of the cycle, $\Delta\Gamma=\vdGFive\pm\vedGFive$
($p_{\rm null}\vpdGFive$), as the flux--index relation predicts, leaving a
residual offset of $\vdGresFixedFive\pm\verelOlsFive$. If the cycle is
periodic, an achromatic Doppler modulation of a power law would leave a
positive residual ($p\vsimNtwopresFive$), whereas a periodic component with
the spectral response of the stochastic variability, or a Doppler shift of a
log-parabola with an illustrative curvature, $b=0.25$, about three times the
4FGL-DR4 value, reproduces both. \sfour\ shows no significant
offset.}
{The candidate maxima of \sfive\ show no additional index contrast beyond
that of its bright stochastic states, whereas \pgs\ shows no detected phase
dependence.}


\maketitle

\section{Introduction}
\label{sec:intro}

The gamma-ray variability of blazars is dominated by stochastic, red-noise
processes \citep[e.g.,][]{abdo2010b,vaughan2016}. A small number of sources have
nonetheless been reported to show year-scale quasi-periodic oscillations
(QPOs) in light curves of the Large Area Telescope (LAT) on board
\textit{Fermi} \citep[e.g.,][]{ackermann2015,penil2020,ren2023,rico2025}.
Their physical origin is debated. Geometric models attribute the modulation to
a periodic change of the Doppler factor $\delta$, for example through jet
precession or a helical trajectory, possibly driven by a supermassive binary
black hole \citep[e.g.,][]{begelman1980,rieger2004,liska2018}. Intrinsic, plasma-driven models attribute it to periodic particle injection,
shocks, or magnetic reconnection \citep[e.g.,][]{kirk1998,giannios2009},
possibly modulated by changes in the accretion flow that feeds the jet.

Flux periodicity alone cannot discriminate between these alternatives. The
spectral behavior across the cycle can, provided that it is compared with the
spectral behavior of the stochastic variability of the same source. The
flux of a discrete emitting region moving with Doppler factor $\delta$ scales as
$\delta^{3+\alpha}$ for synchrotron and synchrotron self-Compton (SSC) emission
and as $\delta^{4+2\alpha}$ for external Compton (EC) scattering of photons from
the broad-line region or the dusty torus, where $\alpha$ is the energy spectral
index \citep{dermer1995}. In both cases a rise in $\delta$ boosts a soft
spectrum more than a hard one. For a single power law it changes only the
normalization, and a modulation of $\delta$ alone is then achromatic, even if
the stochastic variability is not. A curved spectrum behaves differently,
because a change of $\delta$ also shifts the spectrum in energy. On the
high-energy side of a spectral peak, where the spectrum steepens with
increasing energy, a rise in $\delta$ hardens the observed spectrum, and for a log-parabola \citep{massaro2004} the local photon index
changes by an amount set by the curvature and by the ratio of the Doppler
factors. An intrinsic flare that raises the electron energies has the same
effect on that side of the peak. \citet[][hereafter MD26]{madero2026} compared the phase-resolved and stochastic spectral behavior of the high-synchrotron-peaked (HSP) BL~Lac object \pgs\ and
found an achromatic QPO phase profile coexisting with chromatic stochastic
variability. \citet[][hereafter DDM26]{dominguez2026} reported an achromatic
phase profile in
\pkstwo, together with a rare spectral hardening event \citep{dinesh2025} that
falls at the QPO trough.

DDM26 and \citet{dominguez2026rnaas} interpreted both sources with two
components that differ in spectral index. The softer one, boosted more
strongly, can dominate the flux maxima and reduce the relative contribution of
flares assumed to have a harder spectrum; they called this picture geometric
masking. The picture assumes that both components share the same Doppler
factor, whereas spine--sheath models require different Doppler factors for the
two parts of the jet \citep{ghisellini2005}. It neglects the energy dependence
of the flux ratio of the components, which scales as
$E^{-(\alpha_{\rm s}-\alpha_{\rm h})}$ for soft and hard indices
$\alpha_{\rm s}$ and $\alpha_{\rm h}$, and the soft spectrum of the more
strongly boosted component is an assumption, not a measured property. Both
BL~Lac objects are HSP sources, with weak external photon fields and GeV
emission produced by SSC scattering. In flat-spectrum radio quasars (FSRQs),
the GeV emission is dominated by EC scattering \citep[e.g.,][]{sikora1994}
and the LAT band lies on the high-energy side of the inverse-Compton peak
\citep[e.g.,][]{fossati1998}, where both a rise in $\delta$ and an intrinsic
flare harden the observed spectrum. FSRQs are therefore expected to be harder
at their maxima when the flux rise comes from a higher $\delta$ or from an
intrinsic flare that raises the electron energies, and in the masking picture they are
expected to be spectrally unmasked (DDM26). To our knowledge, a phase-resolved spectral test of an FSRQ QPO candidate has not been published.

The difficulty lies in the choice of sources, because most published
gamma-ray QPO claims have not survived extended baselines, stricter red-noise
calibration, and look-elsewhere corrections
\citep[e.g.,][]{penil2025c,penil2026,maldonado2026,dinesh2026}. We select the two FSRQs
with the strongest locally significant evidence for a year-scale gamma-ray
QPO, \sfive\ and \sfour, and apply the phase-resolved spectral analysis of
MD26 and DDM26 to the light curves of the \lat\ Light Curve Repository
\citep[LCR;][]{lcr}\footnote{\url{https://fermi.gsfc.nasa.gov/ssc/data/access/lat/LightCurveRepository/}}. Neither periodicity is significant
once the trials of the searches that found them are included, and the
analysis is therefore conditional on the candidate periods. Its main result,
however, compares the spectral response of the maxima of the candidate cycle
with that of the other bright states of the same source, and it remains informative even if those maxima recur by chance.

Relative to MD26 and DDM26, we add two methodological elements. The photon
flux of a free-index likelihood fit depends on the fitted photon
index, and the two quantities whose correlation is measured are therefore not
independent. We measure the flux--index relation with three brightness
variables on which this coupling acts in opposite directions, and with
the flux at a fixed energy close to the decorrelation energy, on which it is
weakest. In addition, a phase dependence of the index is
expected whenever the modulated flux obeys the flux--index relation of the
source, and the relevant question is whether the periodic flux component has
the same spectral response as the stochastic variability. We address it with end-to-end simulations of the full analysis under explicit
hypotheses.

\section{Source selection}
\label{sec:sample}

\citet{penil2026} reanalyzed 52 previously reported gamma-ray periodicity
candidates, 28 of them FSRQs, with 17.3\,yr of LCR data, three period-search
methods, and four stochastic null models. Only eight retain a local
significance of at least $2\sigma$, and four of them are FSRQs: \sfive\
($3.1\pm0.3$\,yr, $3.7\sigma$), \sfour\ ($3.1\pm0.2$\,yr, $2.2\sigma$),
PKS\,0215$+$015 ($3.3\pm0.3$\,yr, $2.0\sigma$), and S3\,0458$-$02
($4.0\pm0.4$\,yr, $2.0\sigma$). We select the first two; the other two have
lower significance and upper-limit fractions of 13--16\% in 30\,d bins. The
flux was not an explicit criterion, but low upper-limit fractions select bright
sources. Other FSRQs often quoted as year-scale QPO candidates fall below
$2\sigma$ in \citet{penil2026} or, like PKS\,0426$-$380, are classified as
BL~Lac objects in Data Releases 2 and 4 of the fourth
\lat\ source catalog (4FGL-DR2 and 4FGL-DR4; \citealt{4fgl,ballet2020,ballet2023}).

The period of \sfive, about 3.1\,yr, has been reported independently
\citep[e.g.,][]{wang2022,ren2023,rico2025}, modeled as jet precession
\citep{kun2022,kun2024,cerruti2027}, and recovered by a template-periodogram
search \citep{maldonado2026}. Its modulation is among the most stable of a
sample of 120 LAT light curves, with a fractional period drift rate
$\varepsilon$, the power-weighted mean of $\dot P/P$ along the wavelet ridge,
of $0.0015\pm0.0010$\,yr$^{-1}$, although the span free of edge effects contains
fewer than three cycles \citep{dinesh2026}. For \sfour, the forecast test
of \citet{penil2026} is not conclusive, being affected by irregular oscillation
amplitudes and the 2014 outburst, the 15\,GHz light curve shows a modulation of about
3.3\,yr at local significance only \citep{penil2024mwl}, and the gamma-ray
modulation is as stable as that of \sfive\ ($\varepsilon=0.0019\pm0.0014$\,yr$^{-1}$) \citep{dinesh2026}.

For neither source does the local significance survive the trial factor of the
blind searches in which the candidates were found \citep{penil2026}.
Predictions tested on later data do not carry that factor. For \sfive,
forecasts based on data up to 2021 and 2022 preceded the high state of
2023: \citet{wang2022} predicted main and secondary peaks in September 2022 and
April 2023, \citet{ren2023} estimated a maximum near Modified
Julian Date (MJD) 59900 (November 2022),
and \citet{kun2022} predicted a flare before the end of 2024. The brightest
30\,d bin of that high state is centered on April 4, 2023 (MJD 60038). The
forecast test of \citet{penil2026} is also consistent with the extended
data. Throughout this paper, ``QPO'', ``cycle'',
and ``phase'' refer to these candidate periodicities, and every significance
quoted for a period is local to the source.

\section{Data and methods}
\label{sec:data}

\subsection{Light curves and data selection}
\label{sec:lcr}

We used the LCR light curves \citep{lcr} of 4FGL~J1048.4$+$7143 and
4FGL~J1146.9$+$3958 in the 0.1--100\,GeV band \citep{atwood2009,4fgl}. They were retrieved
from the LCR query service on August 18, 2026, with the repository threshold at
its lowest setting, a test statistic (TS) of at least 1. At the redshifts of the two quasars, $z=1.150$ and 1.088, respectively
\citep{massaro2015}, absorption by the extragalactic background light affects
their spectra only above a few tens of GeV
\citep[e.g.,][]{dominguez2011,saldana2021}, where they contribute few photons
per 30\,d bin. Since this absorption does not vary with time, it cannot produce
a phase-dependent or flux-dependent change of the index. The LCR fits use the 4FGL-DR2 source models
\citep{ballet2020,lcr}. Both targets are log-parabolas in these models,
$dN/dE\propto(E/E_{\rm b})^{-\Gamma-b\ln(E/E_{\rm b})}$, with scale energies
$E_{\rm b}=0.70$ and 0.53\,GeV and curvatures $b=0.085$ and 0.067 for \sfive\
and \sfour, respectively. In the free-index fits the slope $\Gamma$ at
$E_{\rm b}$ is free in every bin and $b$ is fixed at its catalog value; in the
fixed-index fits $\Gamma$ is also fixed, at its catalog value
$\Gamma_{\rm cat}$. Throughout this paper $\Gamma$ is this slope, which we call
the photon index; as is usual for LAT photon indices, we quote it, and
all index differences and residuals, to two decimals. Because $b$ is fixed, a difference of $\Gamma$ between two
bins is the same difference of the local photon index at every energy. The
repository provides no fits with free curvature, and whether the curvature
changes from bin to bin cannot be tested with these data. The products also
lack paired power-law and log-parabola likelihoods for testing whether
curvature is required in a given bin. The flux--index
analysis relies on this description and does not test it. The bins are centered between MJD 54698 and 61238, a
baseline of 17.9\,yr. For each source we used four configurations: 30\,d and 7\,d bins,
each with the photon index free in every bin and with the index fixed at
$\Gamma_{\rm cat}$. The 30\,d bins are the reference cadence, as
in MD26 and DDM26; the 7\,d bins are a
cross-check. The current incremental catalog, 4FGL-DR4
\citep[\texttt{gll\_psc\_v35};][]{ballet2023}, is used only for the
comparison curvature of each source and for the fixed evaluation energies
of Eq.~(\ref{eq:fe}) (Sects.~\ref{sec:degeneracy}, \ref{sec:sims}, and
\ref{sec:mechanism}).

Every light curve was first subjected to three quality cuts, in order. (1) We
rejected bins whose likelihood fit did not converge. (2) We rejected detected
bins with a vanishing or nonfinite flux uncertainty. (3) We rejected bins in
which the ratio $F/\sqrt{\rm TS}$ exceeds ten times its median over the light
curve; this ratio tracks the per-bin sensitivity, and a large value flags an
unconstrained likelihood and not a genuine flare, which raises $F$ and TS
together. These cuts implement the warning of \citet{lcr} against using
nonconverged bins in variability studies. Nonconverged fits and vanishing
flux errors are also excluded in the template-periodogram search of
\citet{maldonado2026}. For our two bright sources
they remove at most two bins per light curve (Table~\ref{tab:sample}).

The free- and fixed-index light curves were then matched bin by bin,
excluding any bin rejected in either product. For the
spectral analysis we retained bins with ${\rm TS}\geq4$ in both fits, no
upper-limit flag in either, finite and positive fluxes, a finite photon-index
uncertainty smaller than unity, and a free-index flux uncertainty smaller
than half the flux. The ${\rm TS}\geq4$ threshold is the one adopted by
MD26 and DDM26. No criterion refers to the
measured flux--index relation. The reference sample contains $\vNFive$ bins
for \sfive\ and $\vNFour$ for \sfour\ (Table~\ref{tab:sample}). Missing bins
are never interpolated, except on the regular grid used internally by the singular spectrum analysis (SSA; Sect.~\ref{sec:ssa}); all statistics are computed on the
observed bins.

\begin{table*}
\caption{Sample and reference data set (30\,d bins).}
\label{tab:sample}
\centering
\begin{tabular}{lccccccccc}
\hline\hline
Source & 4FGL Name & Quality cuts & $N_{\rm pair}$ & $N$ & $\widetilde{\rm TS}$ & $\Gamma_{\rm cat}$ & $\tilde{\Gamma}$ & $\chi^2_\nu$ & $\sigma_{\rm XS}$ \\
\hline
S5 1044+71 & J1048.4+7143 & 2+0+2 & 216 & 188 & 179 & 2.20 & 2.29 & 3.41 & 1.4 \\
S4 1144+40 & J1146.9+3958 & 1+0+0 & 218 & 198 & 95 & 2.32 & 2.37 & 1.57 & 0.8 \\
\hline
\end{tabular}
\tablefoot{``Quality cuts'' lists the bins removed from the free- and fixed-index light curves together, as nonconverged + vanishing or nonfinite flux error + likelihood-inconsistent ($F/\sqrt{\rm TS}$ test). $N_{\rm pair}$ is the number of 30\,d bins present in both light curves after these cuts, and $N$ the number retained by the screening of Sect.~\ref{sec:lcr} (TS\,$\geq4$ in both fits). $\widetilde{\rm TS}$ is the median fixed-index TS, $\Gamma_{\rm cat}$ the catalog index at which the fixed-index fit is frozen, and $\tilde{\Gamma}$ the median free-index photon index. $\chi^2_\nu$ refers to a weighted constant fit to the photon index series ($p<10^{-6}$ for both sources), and $\sigma_{\rm XS}$ is the significance of the excess variance of the index \citep{vaughan2003}.}
\end{table*}

\subsection{Baseline removal}
\label{sec:ssa}

We removed the secular baseline with SSA
\citep[e.g.,][]{broomhead1986,vautard1989,golyandina2013} following
\citet{rico2025}. The light curve is placed on a regular 30\,d grid, gaps are
filled by linear interpolation for the decomposition only, and the trajectory
matrix is built with a window length $L=0.4N$ ($L=87$). In SSA an oscillation
appears as a pair of consecutive reconstructed components (RCs) with similar
singular values, the analog of a sine--cosine pair, whereas a slow trend
appears as a single component. We therefore adopt a fixed rule: the baseline is
the leading component, RC\,0. In both sources RC\,0 has a characteristic
timescale of about 18\,yr and carries 47\% (\sfive) and 62\% (\sfour) of the
summed squared singular values, while RC\,1 and RC\,2 form a pair with timescales of 3.0--3.6\,yr,
which we identify with the candidate periodicity. The rule is not adapted to
the data, and it is applied unchanged to every simulated light curve
(Sect.~\ref{sec:sims}). The detrended flux is
$F-F_{\rm base}$, with $F_{\rm base}$ evaluated at the observed epochs; the
baseline is positive at all epochs. Figure~\ref{fig:ssa} shows RC\,0,
RC\,1, and RC\,2, the detrended light curve, and the residuals after subtraction
of RC\,0--2. We repeated the analysis for $L=0.3N$ and
$0.5N$ (Appendix~\ref{sec:checks}).

\subsection{Timing}
\label{sec:timing}

We computed the Lomb--Scargle periodogram \citep{lomb1976,scargle1982} of the
detrended fixed-index light curve (${\rm TS}\geq4$) over periods of 1--6\,yr.
The fixed-index curve is used for timing because its flux scatter is smaller
at low significance. The period is the peak of the periodogram (Fig.~\ref{fig:ssa}). We quote the
half width at half maximum of the peak as a measure of its width; with fewer
than six cycles it is not a formal confidence interval. As in
MD26 and DDM26, we do not recalculate the
significance of the periodicity. The two candidates are taken from
\citet{penil2026}, who calibrate it against several red-noise models, and our
periods serve to define the phase.

The phase was defined by a weighted sinusoidal fit to the detrended
fixed-index light curve at the measured period, $F-F_{\rm base}=c+A\cos[2\pi(t-t_{\rm max})/P]$
with weights $1/\sigma_F^2$ (Fig.~\ref{fig:ssa}), with $\phi=0$ at the fitted flux maximum closest to the middle of the
baseline, a flux maximum as in DDM26; any other fitted maximum gives the same
phases. The ephemeris is defined by the flux alone and is
strictly periodic. A phase assigned cycle by cycle would align $\phi=0$ with
individual flares, which in a source that is harder when brighter would by
itself push the index offset toward negative values, and the low period drift
of both sources \citep{dinesh2026} supports a strictly periodic ephemeris. We
defined the peak window as $|\phi|<0.25$ and the trough window as
$0.25\leq\phi<0.75$, the same for both sources. The trough window is
always the complement of the peak window, and since the half-width of 0.25 is
a convention, we also varied it between 0.15 and 0.35 with the period and
epoch fixed (Appendix~\ref{sec:checks}). Because $\Ffix$ is not
entirely independent of the index (Sect.~\ref{sec:degeneracy}), we also
derived the ephemeris from the free-index flux, from the fixed-index TS,
and from the maximum of the SSA oscillatory pair, which carries no bin-level
spectral information, and we fitted the epoch on one half of the light curve
while measuring the offset on the other (Appendix~\ref{sec:checks}).

\subsection{The flux--index coupling of likelihood light curves}
\label{sec:degeneracy}

The photon flux reported by a free-index likelihood fit, $\Ffree$, is
reconstructed over 0.1--100\,GeV from the detected counts using the fitted
index. Because the LAT acceptance rises steeply between 0.1 and $\sim1$\,GeV,
a statistical fluctuation of the fitted index toward softer values implies a
larger population of undetected low-energy photons and therefore a larger
reported flux, at fixed data. The noise of the fitted index thus enters
$\Ffree$ with a positive sign, and any correlation computed between $\Ffree$
and $\Gamma$ inherits a contribution in the softer-when-brighter direction.
Its size grows with the index measurement variance, that is, toward faint
bins and short cadences. The flux at the decorrelation energy, at which
the uncertainties of the fitted flux and index are uncorrelated, is free of
this coupling. The LCR does not provide the decorrelation energy of each bin, but the
differential flux at any chosen energy $E_0$ follows from $\Ffree$, $\Gamma$,
and the fixed curvature of each bin as
\begin{equation}
F_{E_0}=\frac{\Ffree\,S(E_0)}{\int_{E_1}^{E_2}S(E)\,{\rm d}E},
\label{eq:fe}
\end{equation}
where $S(E)=\exp(-\Gamma x-bx^2)$, $x=\ln(E/E_{\rm b})$, $E_1=0.1$, and
$E_2=100$\,GeV; for $b=0$ it reduces to the power-law
expression. The decorrelation energy of an individual
30\,d fit is not known. We evaluated Eq.~(\ref{eq:fe}) at the 4FGL-DR4 pivot
energies, used as fixed evaluation energies, $E_{\rm p}=0.76$ and 0.56\,GeV for \sfive\ and \sfour, which are the
decorrelation energies of the catalog fits, and at 0.5 and 1\,GeV. A flux
evaluated above (below) the decorrelation energy of a bin retains a coupling
in the harder-when-brighter (softer-when-brighter) direction.

We use three brightness variables in addition to $F_{E_{\rm p}}$. The first is $\Ffree$ itself, the
quantity used in previous work, which is biased toward softer-when-brighter
values. The second is the fixed-index flux $\Ffix$, from the fit of the same bin with
the index frozen at $\Gamma_{\rm cat}$. It does not inherit the index noise,
but a genuine change of the index shifts it in the opposite direction, which
biases it toward harder-when-brighter values. The third is the
fixed-index test statistic ${\rm TS}_{\rm fixed}$. It is not a brightness measurement but a detection statistic of the same
photon likelihood. At fixed flux a harder spectrum yields a larger TS, which
biases it toward harder-when-brighter values, and we use it only as a sign
diagnostic. Separately, the TS threshold of the selection preferentially
retains hard fits among faint bins, which acts on all three correlations in
the softer-when-brighter direction.
The three variables are derived from the same photons and are not independent
measurements. However, the couplings act on them in different directions, and
a shared sign is less readily explained by these opposing biases alone. The free-index
flux is the only variable whose bias acts against a harder-when-brighter
relation, and it is the conservative one for that sign. The couplings
also bias the slope of the relation. We use the slope of each variable to
predict the phase offset expected for that same variable
(Sect.~\ref{sec:stats}), and the fixed-index slope to calibrate the
simulations (Sect.~\ref{sec:sims}). Using the same variable for the slope and
the prediction does not guarantee that the biases cancel, and we therefore
compare the predictions of the different variables. A calibration of these
biases is deferred to work in preparation.

For each variable we computed the Pearson ($r$) and Spearman ($\rho$)
coefficients with the photon index, for the observed and the SSA-detrended
flux, following MD26. The nominal coefficients are computed on
the unperturbed data. We estimated their spread by perturbing flux and index
within their Gaussian errors (2000 realizations) and with a moving block
bootstrap \citep{kunsch1989} that resamples (flux, index) pairs jointly in
blocks of $k=4$ consecutive bins. We also report the two-sided probability of
the coefficient under a null in which blocks of six consecutive index values
are shuffled in time while the brightness variable is kept fixed ($10^4$
realizations). This null preserves the temporal correlation of each series but not the
within-bin covariance between flux and index. It therefore tests for a
correlation of any origin, including the coupling, and we use its
probabilities only to describe the data, not as evidence for an intrinsic
relation.
Finally, we report the unweighted least-squares slope
$\beta\equiv{\rm d}\Gamma/{\rm d}\ln F$ for the two fluxes and for
$F_{E_{\rm p}}$, with block-bootstrap uncertainties. We also tested whether the photon index varies
at all, with a weighted $\chi^2$ test against a constant and with the excess
variance
$\mathrm{Var}(\Gamma)-\langle\sigma_\Gamma^2\rangle$ and its uncertainty
\citep{vaughan2003}.

\subsection{Phase-resolved statistics}
\label{sec:stats}

We used three statistics. The primary one is the difference between the
inverse-variance weighted mean indices in the peak and trough windows,
\begin{equation}
\Delta\Gamma=\bar\Gamma_{\rm pk}-\bar\Gamma_{\rm tr},\qquad
\bar\Gamma_{w}=\frac{\sum_{i\in w}\Gamma_i/\sigma_i^2}{\sum_{i\in w}1/\sigma_i^2},
\label{eq:dg}
\end{equation}
where $\sigma_i$ is the index uncertainty of bin $i$ and $w$ denotes a window.
The second is the amplitude $A_\Gamma=(a_1^2+b_1^2)^{1/2}$ of the first
harmonic $\Gamma(\phi)=a_0+a_1\cos2\pi\phi+b_1\sin2\pi\phi$, fitted by least
squares with weights $1/\sigma_i^2$ (Fig.~\ref{fig:phase}), and the third is
the two-sample Kolmogorov--Smirnov distance between the index distributions of
the two windows. The Spearman rank correlation coefficient between $\Gamma$ and $\phi$
used in MD26 and DDM26 is insensitive to an index
change centered on $\phi=0$, which splits between both ends of the interval.
We quote it for comparison, and for \pgs\ and \pkstwo\ the
$\Delta\Gamma$ statistic confirms the absence of a phase dependence
(Sect.~\ref{sec:context}). The descriptive null
distributions of all statistics were obtained by shuffling blocks of six
consecutive index values (with their uncertainties) in time ($10^4$ realizations), which keeps the
observed epochs, and therefore the phase sampling, unchanged while destroying
any phase locking. The block length exceeds twice the integrated
autocorrelation time of the index series, $\tau=1+2\sum_{k\geq1}\hat\rho_k$,
where $\hat\rho_k$ is the sample autocorrelation of the index at a lag of $k$
successive retained bins and the sum runs over the initial run of positive values, which gives $\tau=$
$\vtauGFive$ and $\vtauGFour$ bins for the two sources; Appendix~\ref{sec:checks} shows the dependence on block
length. The uncertainty of $\Delta\Gamma$ is the standard deviation of a moving
block bootstrap with $k=6$, about twice the formal error. This null tests
whether the index depends on phase at all; whether that dependence exceeds what
the flux--index relation implies is tested with the simulations of
Sect.~\ref{sec:sims}.

We compared $\Delta\Gamma$ with the offset that the flux--index
relation predicts from the flux contrast of the windows,
\begin{equation}
\Delta\Gamma_{\rm pred}=\beta\left(\langle\ln F\rangle_{\rm pk}-\langle\ln F\rangle_{\rm tr}\right),
\label{eq:pred}
\end{equation}
where $\beta$ is the slope of Sect.~\ref{sec:degeneracy} and
$\langle\ln F\rangle_w$ is the unweighted mean over the bins of window $w$. Both
$\beta$ and these means are unweighted. A weighted fit is dominated by the few
brightest bins, which lie in the peak window and are the bins whose offset is
being tested, whereas the unweighted slope uses the full flux range. The
test itself is the residual offset, Eq.~(\ref{eq:dg}) applied to the residual
index
\begin{equation}
\Gamma^{\rm res}_i=\Gamma_i-\beta\left(\ln F_i-\langle\ln F\rangle\right),
\label{eq:res}
\end{equation}
where $\langle\ln F\rangle$ is the mean over all bins. Because
Eq.~(\ref{eq:dg}) is linear, $\Delta\Gamma_{\rm res}=\Delta\Gamma-\beta\,(\overline{\ln F}_{\rm pk}-\overline{\ln F}_{\rm tr})$,
where the bars denote means with the weights $1/\sigma_i^2$ of
Eq.~(\ref{eq:dg}). The residual is therefore the part of the observed offset
that the relation does not account for, evaluated with the same weights as
$\Delta\Gamma$, whereas $\Delta\Gamma_{\rm pred}$ describes the mean flux
contrast of the windows and is quoted for comparison. Both were evaluated for
the free- and the fixed-index flux and for $F_{E_{\rm p}}$, with moving block
bootstrap uncertainties ($k=6$). To test the assumed linear form, we replaced
the line in Eq.~(\ref{eq:res}) by a line fitted with weights $1/\sigma_i^2$, a
quadratic in $\ln F$, a line fitted to the bins of the trough window alone, and
a line fitted with each cycle left out in turn and applied to that cycle
(Fig.~\ref{fig:altfits}).

\subsection{End-to-end simulations of the phase test}
\label{sec:sims}

To see what different spectral responses of a periodic component would
produce, assuming that the candidate periodicity is real, we built a generative
model calibrated on each source and passed it through the complete analysis.
The log-flux at the observed epochs $t_i$ is
\begin{equation}
\ln F(t_i)=\ln F_{\rm base}(t_i)+c+A\cos\left[2\pi(t_i-t_0)/P\right]+x(t_i),
\label{eq:sim}
\end{equation}
where $F_{\rm base}$ is the observed SSA baseline, $c$ and $A$ are the offset
and amplitude of a weighted sinusoidal fit to $\ln(F/F_{\rm base})$ at the
observed period $P$, $t_0$ is drawn uniformly within a cycle, and $x$ is red
noise with a power-law spectrum whose slope and variance are fitted to the
residuals of that fit (Appendix~\ref{sec:valid}). The measured flux, TS, and index
uncertainty follow their observed dependence on flux
(Appendix~\ref{sec:valid}), a simplified version of the selection of
Sect.~\ref{sec:lcr} is applied (${\rm TS}\geq4$ and a fractional flux error
below 0.5 select the bins used for timing, and an index error below unity
additionally selects the spectral bins),
and each realization is detrended, timed, and folded exactly as the data. We
ran $10^4$ realizations per hypothesis; the recovered period lies within the
observed peak width in at least 96\% of them, and Fig.~\ref{fig:examples}
shows one realization of each hypothesis. The quoted probabilities are
empirical lower-tail probabilities of each statistic, with 95\%
Clopper--Pearson intervals, not probabilities of the hypotheses. We considered four
hypotheses for the intrinsic index, $\Gamma_{\rm true}(t_i)=\Gamma_0+g(t_i)+\sigma_{\rm int}\,n_i$,
where $\Gamma_0$ is the weighted mean index, $n_i$ is a standard normal
deviate, and $\sigma_{\rm int}^2$ is the positive part of the observed index variance
minus the mean squared index error and the variance contributed by $g$ (zero
for N1--N3).

\begin{description}
\item[N0:] no flux--index relation and an achromatic periodic component, $g=0$.
\item[N1:] an achromatic periodic component (a Doppler modulation of a power
law) superposed on a stochastic flux--index relation, $g=\beta_x\,(x-\langle x\rangle)$.
\item[N2:] as N1, plus the index change that a Doppler modulation produces
when the comoving spectrum is a log-parabola, with the 4FGL-DR4
curvature $b$ of each source (and, for \sfive, also $b=0.10$,
\citealt{kun2022}, and $b=0.25$, an illustrative curvature within the
range inferred if the entire contrast is Doppler driven; Sect.~\ref{sec:mechanism}) and $p=2+\Gamma$ (SSC) or $2+2\Gamma$
(EC emission) for the Doppler exponent of the photon flux, $g=\beta_x\,(x-\langle x\rangle)+k\,A\cos[2\pi(t_i-t_0)/P]$ with
$k=-2b/p$.
\item[N3:] the periodic component obeys the same relation as the stochastic
variability, $g=\beta\,(\ln F-\langle\ln F\rangle)$.
\end{description}

\noindent The coefficient $k$ of N2 follows from the change of the
local photon index of a log-parabola \citep{massaro2004} between Doppler
factors $\delta_1$ and $\delta_2$,
\begin{equation}
\Delta\Gamma=-2b\ln(\delta_2/\delta_1),
\label{eq:lp}
\end{equation}
the same at every energy, combined with a photon flux that scales as
$\delta^p$, with $p=2+\Gamma$ for SSC and $2+2\Gamma$ for EC emission
\citep{dermer1995}. Appendix~\ref{sec:valid} gives the derivation and its
approximations. Hypothesis N2 also assumes that the whole periodic flux change
is driven by $\delta$.

The slopes $\beta_x$ and $\beta$ are intrinsic, that is, slopes of the true
index on the true log-flux before measurement noise and selection. Each was
calibrated in two fixed-point iterations of 150 realizations each, targeting
the observed fixed-index slope; in the simulations of Table~\ref{tab:sims}
the mean slope of the measured index on the measured $\ln\Ffix$ matches the
observed one within $\vcalDevFive$ for \sfive\
and $\vcalDevFour$ for \sfour. Table~\ref{tab:expect}
lists the sign that each hypothesis predicts for the peak--trough offset and
for the residual offset after the fitted flux--index relation is removed. The
offset alone separates only mechanisms that predict opposite signs; the
residual distinguishes a periodic component with its own spectral response from
one that shares the response of the stochastic variability. The model is
schematic in its treatment of the LAT measurement, and
Appendix~\ref{sec:valid} shows how the results change with the noise and
measurement models.

\begin{table}
\caption{Expected sign of the peak--trough index offset and of the residual
offset for a source with a harder-when-brighter stochastic relation
($\beta<0$).}
\label{tab:expect}
\centering
\small
\setlength{\tabcolsep}{3pt}
\begin{tabular}{lcc}
\hline\hline
Periodic component & $\Delta\Gamma$ & Residual \\
\hline
Achromatic, no relation (N0) & $\approx0$ & $\approx0$ \\
Achromatic, stochastic relation (N1) & $\approx0$ & $>0$ \\
Doppler shift of a log-parabola (N2) & $<0$ & $>0$ at catalog $b$ \\
Same response as stochastic (N3) & $\beta\,\Delta\overline{\ln F}$ & $\approx0$ \\
Two components, soft boosted more & $>0$ & $>0$ \\
\hline
\end{tabular}
\tablefoot{The labels refer to the hypotheses of Sect.~\ref{sec:sims}; the
two-component case is the differential boosting of Sect.~\ref{sec:mechanism},
which we do not simulate. For the Doppler shift of a log-parabola the offset is
set by the curvature and by the range of the Doppler factor, and the sign
of the residual depends on $b$ and $p$ (Table~\ref{tab:sims}). The bar denotes
the weighted mean of Eq.~(\ref{eq:dg}).}
\end{table}

\section{Results}
\label{sec:results}

\subsection{Light curves and candidate periodicity}
\label{sec:res_timing}

\begin{figure*}
\centering
\includegraphics[width=17cm]{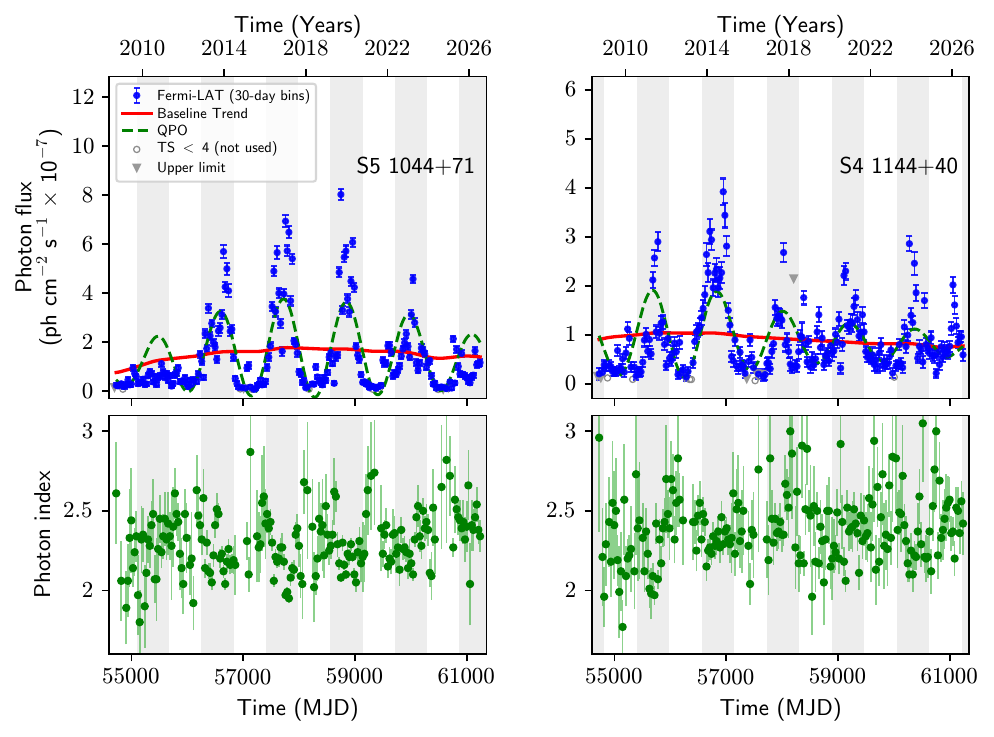}
\caption{Light curves of \sfive\ (left) and \sfour\ (right) in 30\,d bins.
Top: fixed-index \lat\ photon flux (blue circles, $1\sigma$ errors,
${\rm TS}\geq4$) with the SSA baseline (RC\,0, red line) and the baseline plus
the oscillatory pair (RC\,1+2, green dashed line). Open gray circles are bins
with ${\rm TS}<4$ and gray triangles are upper limits; neither is used.
Bottom: photon index from the free-index fits for the selected sample of
Sect.~\ref{sec:lcr} (green circles). Gray bands mark the peak windows of the
candidate cycle, $|\phi|<0.25$.}
\label{fig:lc}
\end{figure*}

\begin{table}
\caption{Timing properties from the 30\,d fixed-index light curves (TS\,$\geq4$).}
\label{tab:timing}
\centering
\small
\setlength{\tabcolsep}{3.5pt}
\begin{tabular}{lccccc}
\hline\hline
Source & $P$ (yr) & $P_{\rm lit}$ (yr) & $N_{\rm cyc}$ & $A_{\rm frac}$ & $t_{\rm max}$ (MJD) \\
\hline
S5 1044+71 & 3.16$\pm$0.44 & $3.1\pm0.3$ & 5.6 & 0.55 & 57694 \\
S4 1144+40 & 3.18$\pm$0.34 & $3.1\pm0.2$ & 5.6 & 0.39 & 58018 \\
\hline
\end{tabular}
\tablefoot{$P$ is the Lomb--Scargle peak of the SSA-detrended light curve in the 1--6\,yr band, with the half width at half maximum of the peak, which measures the width of the peak and is not a formal confidence interval. $P_{\rm lit}$ is the period of \citet{penil2026}, whose significance of the periodicity we adopt. $N_{\rm cyc}$ is the number of cycles in the baseline and $A_{\rm frac}$ the fitted sinusoidal amplitude divided by the mean flux. $t_{\rm max}$ defines $\phi=0$.}
\end{table}

The light curves are shown in Fig.~\ref{fig:lc}. The light curve of \sfive\ displays four large, regularly spaced flux maxima between 2013 and 2023, each lasting about
a year, and lower-amplitude activity before and after. That of \sfour\ is dominated by a major outburst in 2014 and shows weaker maxima afterwards. The Lomb--Scargle
periodograms peak at $P=\vPFive$\,yr for \sfive\ and $\vPFour$\,yr for
\sfour, with peak half widths of $\vPerrFive$ and $\vPerrFour$\,yr, consistent
with \citet{penil2026} and, for \sfive, with the 3.17\,yr recovered by
the template-periodogram search of \citet{maldonado2026}, which uses 7\,d bins
(Table~\ref{tab:timing}).

The ephemeris places the most recent maximum of \sfive\ in April 2026, only
partly covered by the data; in our 30\,d light curve it is weak. The preceding
maximum, near MJD 59998 in the ephemeris and with the brightest 30\,d bin
on April 4, 2023, followed the forecasts based on earlier data
(Sect.~\ref{sec:sample}). The next maxima fall in June 2029 for
\sfive\ and April 2027 for \sfour, in agreement with the phase-folding
forecasts of \citet{penil2026} (April 2026 and May 2029 for \sfive, and
May 2027 for \sfour).

\subsection{Variability of the photon index}
\label{sec:res_var}

A weighted constant fit to the photon index gives $\chi^2_\nu=\vchiGFive$ for
\sfive\ ($p\approx\vpchiGFive$) and $\vchiGFour$ for \sfour\
($p\approx\vpchiGFour$): the index varies in both sources. The excess
variance, which weights all bins equally and is therefore dominated by the
faintest and least precisely measured bins, is detected at only
$\vxsGFive\sigma$ and $\vxsGFour\sigma$ (Table~\ref{tab:sample}). The intrinsic
index dispersion is thus small compared with the single-bin uncertainties of
the faint bins, and is carried mainly by the bright bins. This is the regime
in which the coupling of Sect.~\ref{sec:degeneracy} can dominate a flux--index
correlation computed with $\Ffree$.

\subsection{The flux--index relation}
\label{sec:res_fi}

\begin{table*}
\caption{Flux--index correlations (30\,d, TS\,$\geq4$ in both fits).}
\label{tab:corr}
\centering
\begin{tabular}{llccccc}
\hline\hline
Source & Variable & $r\pm1\sigma$ & $\rho\pm1\sigma$ & 95\% interval ($\rho$), block & $p_{\rm null}(\rho)$ & $\beta={\rm d}\Gamma/{\rm d}\ln F$ \\
\hline
S5 1044+71 & $F_{\rm free}$ & $-$0.34$\pm$0.04 & $-$0.23$\pm$0.05 & [$-$0.45, $-$0.02] & 0.021 & $-$0.050$\pm$0.022 \\
 & $F_{\rm fixed}$ & $-$0.41$\pm$0.04 & $-$0.37$\pm$0.06 & [$-$0.55, $-$0.17] & 0.0002 & $-$0.078$\pm$0.017 \\
 & $F_{\rm free}-F_{\rm base}$ & $-$0.37$\pm$0.04 & $-$0.30$\pm$0.05 & [$-$0.48, $-$0.12] & 0.0021 &  \\
 & $F_{\rm fixed}-F_{\rm base}$ & $-$0.42$\pm$0.03 & $-$0.40$\pm$0.05 & [$-$0.56, $-$0.23] & $<2\times10^{-4}$ &  \\
 & ${\rm TS}_{\rm fixed}$ & $-$0.39 & $-$0.40 & [$-$0.57, $-$0.21] & $<2\times10^{-4}$ &  \\
 & $F_{E_{\rm p}}$ & $-$0.43 & $-$0.42 & [$-$0.60, $-$0.24] & $<2\times10^{-4}$ & $-$0.086$\pm$0.016 \\
\hline
S4 1144+40 & $F_{\rm free}$ & $-$0.18$\pm$0.04 & $-$0.12$\pm$0.05 & [$-$0.28, 0.02] & 0.16 & $-$0.047$\pm$0.028 \\
 & $F_{\rm fixed}$ & $-$0.33$\pm$0.04 & $-$0.35$\pm$0.05 & [$-$0.48, $-$0.21] & $<2\times10^{-4}$ & $-$0.126$\pm$0.025 \\
 & $F_{\rm free}-F_{\rm base}$ & $-$0.17$\pm$0.04 & $-$0.11$\pm$0.06 & [$-$0.27, 0.04] & 0.21 &  \\
 & $F_{\rm fixed}-F_{\rm base}$ & $-$0.31$\pm$0.04 & $-$0.30$\pm$0.06 & [$-$0.44, $-$0.16] & 0.0004 &  \\
 & ${\rm TS}_{\rm fixed}$ & $-$0.36 & $-$0.42 & [$-$0.56, $-$0.29] & $<2\times10^{-4}$ &  \\
 & $F_{E_{\rm p}}$ & $-$0.36 & $-$0.40 & [$-$0.53, $-$0.26] & $<2\times10^{-4}$ & $-$0.138$\pm$0.026 \\
\hline
\end{tabular}
\tablefoot{Correlation of the free-index photon index with six brightness variables: the free- and fixed-index photon fluxes, the same fluxes after subtraction of the SSA baseline, the fixed-index test statistic, which is a detection statistic of the same likelihood fit and not an independent brightness measurement, and the differential flux $F_{E_{\rm p}}$ at the 4FGL-DR4 pivot energy (0.76 and 0.56\,GeV), derived from the free-index flux and index of each bin (Eq.~\ref{eq:fe}). Nominal coefficients are computed on the unperturbed data; ``$\pm1\sigma$'' is the spread over 2000 Gaussian perturbations of flux and index within their errors (MD26). The 95\% intervals come from a moving block bootstrap that resamples (flux, index) pairs jointly in blocks of $k=4$ bins. $p_{\rm null}$ is the two-sided probability of $|\rho|$ at least as large when blocks of six consecutive index values are shuffled in time ($10^4$ realizations); this null preserves the temporal correlation but not the within-bin covariance of flux and index, and it therefore tests for a correlation of any origin (Sect.~\ref{sec:degeneracy}). $\beta$ is the ordinary least-squares slope of $\Gamma$ on $\ln F$, with a block-bootstrap uncertainty. The free-index coefficients are biased toward positive (softer-when-brighter) values and the fixed-index and TS coefficients toward negative values (Sect.~\ref{sec:degeneracy}).}
\end{table*}

\begin{figure*}
\centering
\includegraphics[width=17cm]{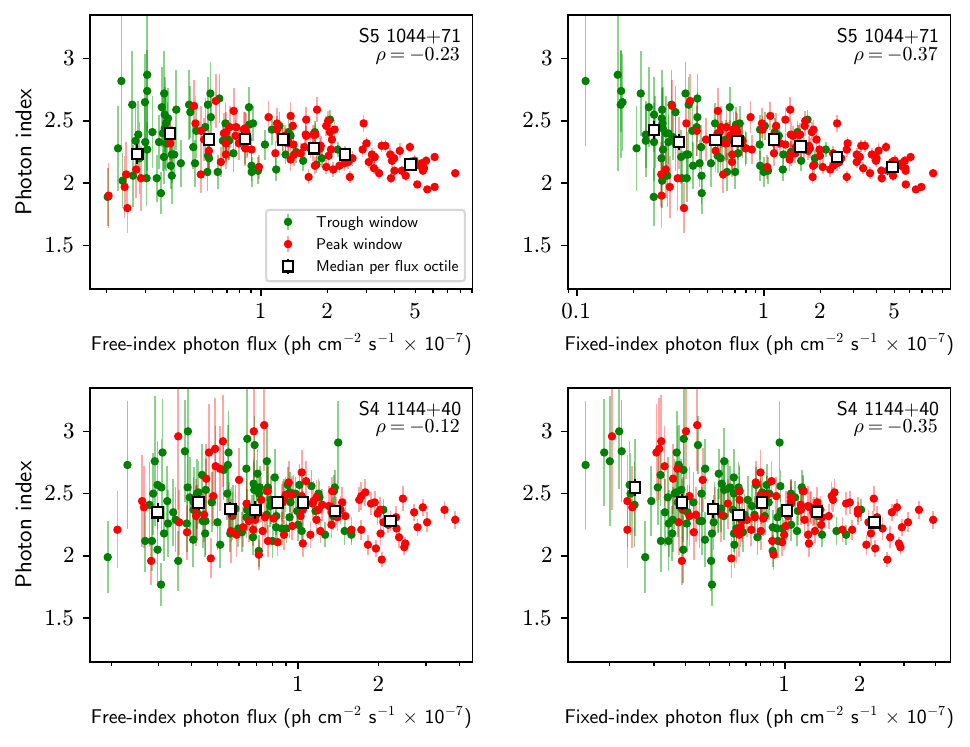}
\caption{Photon index versus free-index flux (left) and fixed-index flux
(right) for \sfive\ (top) and \sfour\ (bottom), 30\,d bins with
${\rm TS}\geq4$ in both fits. Bins in the peak window of the candidate cycle
are shown in red and those in the trough window in green. Open squares are
medians in flux octiles. The quoted values are the Spearman coefficients of
Table~\ref{tab:corr}.}
\label{fig:fi}
\end{figure*}

The flux--index plane is shown in Fig.~\ref{fig:fi} and the coefficients are
listed in Table~\ref{tab:corr}. All coefficients are negative, for both
sources. For \sfive\ the free-index flux gives $\rho=\vrhoFreeFive$
($p_{\rm null}\vpFreeFive$ under the block-shuffle null), the fixed-index flux
$\rho=\vrhoFixedFive$ ($p_{\rm null}\vpFixedFive$), and the TS $\rho=\vrhoTSFive$.
For \sfour\ the corresponding values are $\vrhoFreeFour$
($p_{\rm null}\vpFreeFour$), $\vrhoFixedFour$ ($p_{\rm null}\vpFixedFour$), and $\vrhoTSFour$, respectively, and detrending the flux leaves the picture
unchanged. A harder-when-brighter trend of \sfive\ in the LAT band, derived from free-index fits of adaptively binned light curves, has also been reported by \citet{cerruti2027}.
The flux at the catalog decorrelation energy gives $\rho=\vdecRhoFive$ for
\sfive\ and $\vdecRhoFour$ for \sfour\ ($p_{\rm null}\vdecPFive$ for both), and
between $\vdecRhoMinFive$ and $\vdecRhoMaxFive$ ($\vdecRhoMinFour$ and
$\vdecRhoMaxFour$) for $E_0$ between 0.5 and 1\,GeV (Table~\ref{tab:corr} and
Fig.~\ref{fig:altfits}).

The free-index coefficient is the weakest in both sources, as expected from
the coupling, and it is the conservative one for the sign
(Sect.~\ref{sec:degeneracy}). It is significantly negative for \sfive, which is therefore harder when
brighter. For \sfour\ it is not significant, and the negative sign rests on the
fixed-index flux and the TS, which a genuine index variability alone could make
negative. The flux at a fixed energy has the same sign: at 0.5\,GeV,
$\rho=\vdecRhoHalfFour$ ($p_{\rm null}\vdecPHalfFour$). The monthly
decorrelation energies are unknown, which leaves the direction of any residual
coupling of $F_{E_0}$ uncertain. The measured correlation is negative, but an
intrinsic harder-when-brighter behavior of \sfour\ remains tentative. The
slopes, which we use to predict the phase offsets and to calibrate the
simulations, are $\beta=\vbetaFreeFive\pm\vebetaFreeFive$ (free) and
$\vbetaFixedFive\pm\vebetaFixedFive$ (fixed) for \sfive\ and
$\vbetaFreeFour\pm\vebetaFreeFour$ and $\vbetaFixedFour\pm\vebetaFixedFour$ for
\sfour.

The relation is strongest in the high states. Inside the peak window of
\sfive\ the detrended-flux coefficients are $\rho=\vrhoPeakFreeFive$
$\vciPeakFreeFive$ (free) and $\vrhoPeakFixedFive$ $\vciPeakFixedFive$
(fixed); inside the trough window they are $\vrhoTroughFreeFive$
$\vciTroughFreeFive$ and $\vrhoTroughFixedFive$ $\vciTroughFixedFive$. For
\sfour\ the peak-window values are $\vrhoPeakFreeFour$ and $\vrhoPeakFixedFour$,
and the trough-window values $\vrhoTroughFreeFour$ and $\vrhoTroughFixedFour$.
The trough bins are the faintest, with the largest index uncertainties, and
there the free- and fixed-index coefficients diverge most, as expected from the
coupling. In 7\,d bins the median index uncertainty is 1.6--1.7 times larger
and the gap between the free-index coefficient and the other two widens
(Table~\ref{tab:robust}): for \sfour\ the free-index coefficient vanishes,
$\rho=\vrhoFreeWeeklyFour$, while the fixed-index and TS coefficients remain
negative, $\vrhoFixedWeeklyFour$ and $\vrhoTSWeeklyFour$.

\subsection{Photon index versus phase}
\label{sec:res_phase}

\begin{figure*}
\centering
\includegraphics[width=17cm]{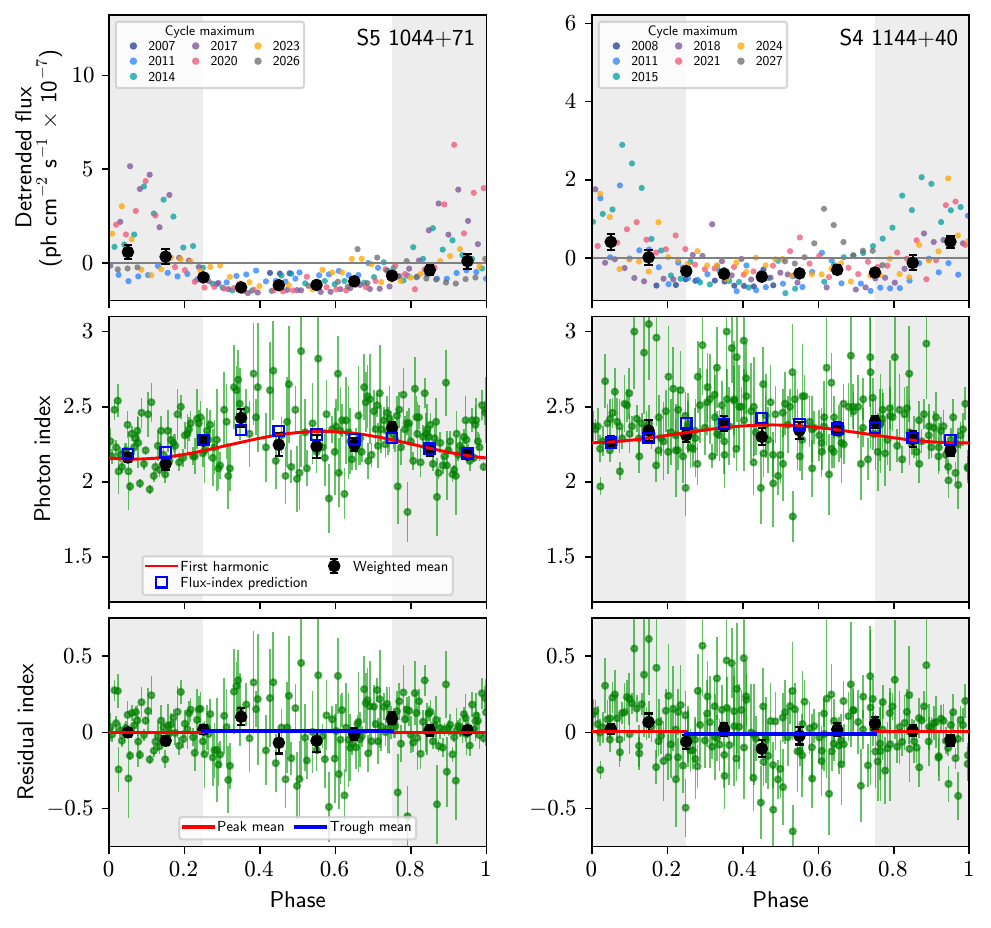}
\caption{Phase-folded flux and photon index. Top: detrended fixed-index flux
folded on the candidate period, colored by cycle (labeled by the year of
its ephemeris maximum, including extrapolated ones), with the weighted mean in phase bins of 0.1 (black circles).
Middle: photon index folded on the same period (green circles), with the
weighted mean in phase bins (black circles) and the first-harmonic fit (red
line). Open blue squares show the weighted mean, in each phase bin, of the
index predicted by the fitted flux--index relation (fixed-index flux) from the
flux of each bin. Bottom: residual index of Eq.~(\ref{eq:res}), relative to
its weighted mean, with the weighted means of the peak (red) and trough (blue)
windows, whose difference is the residual offset. Phase zero is the flux maximum, and the gray bands mark the peak
window, which wraps around the ends of the interval. The values of
$\Delta\Gamma$ are given in Table~\ref{tab:phase}.}
\label{fig:phase}
\end{figure*}

\begin{table*}
\caption{Phase-resolved spectral statistics (30\,d, TS\,$\geq4$ in both fits).}
\label{tab:phase}
\centering
\small
\setlength{\tabcolsep}{4pt}
\begin{tabular}{lcccccccc}
\hline\hline
Source & $\langle\Gamma\rangle_{\rm peak}$ & $\langle\Gamma\rangle_{\rm trough}$ & $\Delta\Gamma$ & $p_{\rm null}(\Delta\Gamma)$ & $A_\Gamma$ ($p_{\rm null}$) & $D_{\rm KS}$ ($p_{\rm null}$) & $\rho(\phi,\Gamma)$ ($p_{\rm null}$) & $\Delta\Gamma_{\rm pred}$ (free / fixed) \\
\hline
S5 1044+71 & 2.18$\pm$0.01 & 2.29$\pm$0.02 & $-0.11\pm0.03$ & 0.011 & 0.09 (0.031) & 0.22 (0.082) & 0.08 (0.43) & $-0.05$ / $-0.09$ \\
S4 1144+40 & 2.28$\pm$0.01 & 2.35$\pm$0.02 & $-0.08\pm0.04$ & 0.077 & 0.06 (0.18) & 0.24 (0.018) & $-$0.14 (0.12) & $-0.03$ / $-0.07$ \\
\hline
\end{tabular}
\tablefoot{Weighted mean indices in the peak ($|\phi|<0.25$) and trough windows and their difference $\Delta\Gamma$; the uncertainty of $\Delta\Gamma$ is the standard deviation of a moving block bootstrap with $k=6$. $A_\Gamma$ is the amplitude of a weighted first-harmonic fit to $\Gamma(\phi)$, $D_{\rm KS}$ the two-sample Kolmogorov--Smirnov distance between the two windows, and $\rho(\phi,\Gamma)$ the Spearman rank correlation coefficient used in MD26 and DDM26, quoted for comparison only. All null probabilities come from shuffling blocks of six consecutive index values in time ($10^4$ realizations). $\Delta\Gamma_{\rm pred}$ is the offset implied by the flux--index slope $\beta$ and the mean $\ln F$ difference between the windows, for the free- and the fixed-index flux.}
\end{table*}

The folded light curves and indices are shown in Fig.~\ref{fig:phase} and the
statistics in Table~\ref{tab:phase}. In \sfive\ the weighted mean index is
$\vgPeakFive\pm\vegPeakFive$ in the peak window and
$\vgTroughFive\pm\vegTroughFive$ in the trough window, a difference
$\Delta\Gamma=\vdGFive\pm\vedGFive$, with $p_{\rm null}\vpdGFive$ under the
block-shuffle null. The first-harmonic amplitude, $A_\Gamma=\vAharmFive\pm\veAharmFive$, has
$p_{\rm null}\vpharmFive$, with the softest phase at $\phi\simeq\vphsoftFive$.
The Spearman coefficient $\rho(\phi,\Gamma)=\vrhophiFive$ is not significant, as
expected for a dip of the index centered on $\phi=0$.

The offset is close to the one expected from the flux--index relation.
The mean $\ln F$ differs between the windows by
$\vdlnFFreeFive\pm\vedlnFFreeFive$ (free) and
$\vdlnFFixedFive\pm\vedlnFFixedFive$ (fixed), and the corresponding slopes
predict (Eq.~\ref{eq:pred})
$\Delta\Gamma_{\rm pred}=\vdGpredFreeFive\pm\vedGpredFreeFive$ and
$\vdGpredFixedFive\pm\vedGpredFixedFive$, both consistent with the observed
offset. The predicted phase profile follows the observed one
(Fig.~\ref{fig:phase}, middle), and after the linear dependence of $\Gamma$
on $\ln\Ffix$ is removed (Eq.~\ref{eq:res}) the residual offset is
$\vdGresFixedFive\pm\verelOlsFive$, consistent with zero
(Fig.~\ref{fig:phase}, bottom). With the weights of Eq.~(\ref{eq:dg}) the
log-flux contrast of the windows is $\vwContrastFive$, larger than the
unweighted one because the bright peak-window bins carry most of the weight;
the relation then accounts for $\vwFittedFive$, and the residual is
$\vdGFive-(\vwFittedFive)=\vdGresFixedFive$. With $F_{E_{\rm p}}$ the slope is
$\beta=\vdecBetaFive\pm\vedecBetaFive$, the prediction
$\vdecPredFive\pm\vedecPredFive$, and the residual
$\vdecResFive\pm\vedecResFive$.

\begin{figure*}
\centering
\includegraphics[width=17cm]{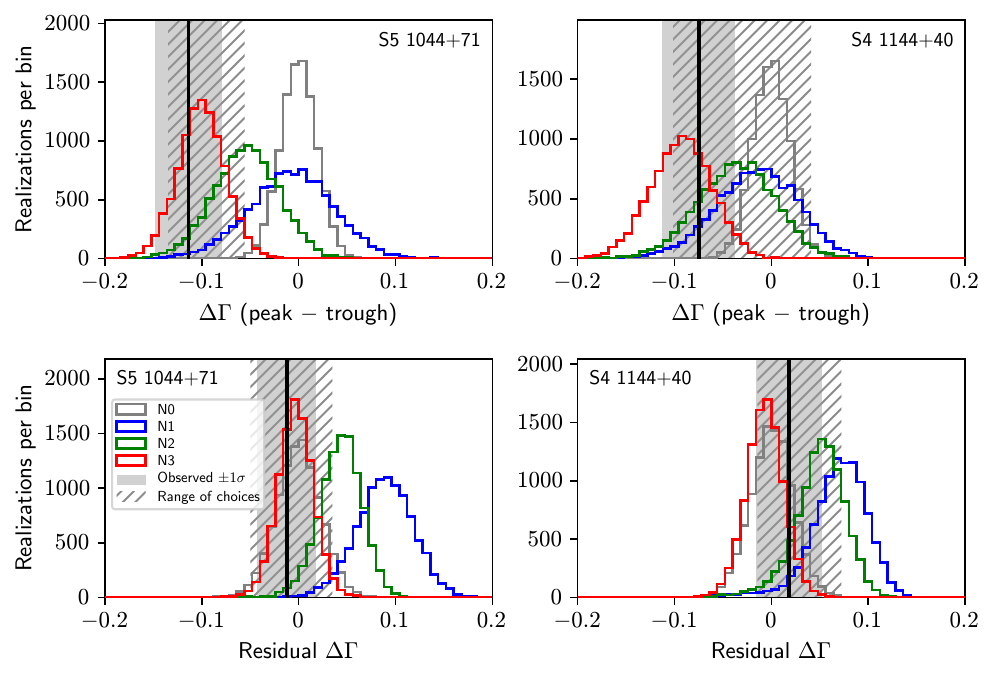}
\caption{End-to-end simulations of the phase test for \sfive\ (left) and
\sfour\ (right). Top: distribution of the peak--trough index difference.
Bottom: distribution of the residual offset after removing the fitted
dependence of $\Gamma$ on $\ln\Ffix$. Histograms show the number of the $10^4$ realizations of each hypothesis
in bins of 0.008 and correspond to the hypotheses
of Sect.~\ref{sec:sims}: N0 (gray), N1 (blue), N2 for the SSC Doppler law (green), and N3
(red). Black vertical lines are the observed values, gray bands their $1\sigma$
bootstrap uncertainties, and hatched bands the range over the selected monthly checks of
Appendix~\ref{sec:checks} (Sect.~\ref{sec:robust}).}
\label{fig:sims}
\end{figure*}

Table~\ref{tab:sims} and Fig.~\ref{fig:sims} compare these values with the
simulations, which assume that the candidate periodicity is real. Under N0
and N1 the simulated offsets are $\vsimNzerodGFive\pm\vsimNzerosdFive$ and
$\vsimNtwodGFive\pm\vsimNtwosdFive$, and the observed offset lies in the lower
tail of the N1 distribution ($p\vsimNtwopFive$). Under N1 the simulated
residual is $\vsimNtworesFive\pm\vsimNtworessdFive$, against the observed
$\vdGresFixedFive$ ($p\vsimNtwopresFive$, 95\% interval
$\vsimNtwopresLoFive$--$\vsimNtwopresHiFive$). The N2 simulations with the
4FGL-DR4 curvature give smaller positive residuals
($p=\vsimNthreeepresFiveNum$--$\vsimNthreebpresFiveNum$). Under N3 both
statistics are reproduced: $\vsimNonedGFive\pm\vsimNonesdFive$
($p\vsimNonepFive$) and $\vsimNoneresFive\pm\vsimNoneressdFive$
($p\vsimNonepresFive$).

The residual is also consistent with zero for other forms of the
relation. Removing a
weighted line, a quadratic in $\ln F$, a line fitted to the trough window
alone, or a line fitted with each cycle left out and evaluated on that cycle
(Fig.~\ref{fig:altfits}) gives $\vrelWlsFive\pm\verelWlsFive$, $\vrelQuadFive\pm\verelQuadFive$,
$\vrelTroughFive\pm\verelTroughFive$, and $\vrelLocoFive\pm\verelLocoFive$
(block-bootstrap uncertainties), compared with
$\vrelOlsFive\pm\verelOlsFive$ for the reference: all are consistent with
zero. Under N1 the weighted and quadratic residuals have simulated means of
$\vsimNtwowlsresFive$ and $\vsimNtwoquadresFive$ ($p\vsimNtwowlspFive$ and
$p\vsimNtwoquadpFive$ at the observed values). The weighted line, which gives most of the weight to the bright peak-window
bins, is steeper than the unweighted one, and its residual lies above
all N3 realizations of that statistic (mean $\vsimNonewlsresFive$).
For N2 with $b=0.25$, the observed weighted-line residual also
exceeds all $10^4$ SSC realizations and all but six of the $10^4$ EC
realizations. This may reflect a departure from the linear relation assumed in
the simulations or scatter not included in the model; N3 and the N2 examples
with $b=0.25$ reproduce the two reference statistics but underpredict the
residual obtained with the weighted line. With alternative noise models (power laws
with slopes changed by $\pm0.5$ and damped random walks), an idealized
measurement, or simulated index errors scaled to the observed median, the N1
residual ranges from $\vvarNtwoResMin$ to
$\vvarNtwoResMax$, with tail probabilities of at most $\vvarNtwoPMax$
(Appendix~\ref{sec:valid}).

In \sfour\ the index is also harder in the peak window,
$\Delta\Gamma=\vdGFour\pm\vedGFour$, but $p_{\rm null}\vpdGFour$ and the
harmonic amplitude, $\vAharmFour\pm\veAharmFour$, is not significant ($p_{\rm null}\vpharmFour$). The offset
agrees with the predictions of its flux--index relation,
$\vdGpredFreeFour\pm\vedGpredFreeFour$ (free) to
$\vdGpredFixedFour\pm\vedGpredFixedFour$ (fixed), and
$\vdecPredFour\pm\vedecPredFour$ with $F_{E_{\rm p}}$, for which the residual
is $\vdecResFour\pm\vedecResFour$. In the simulations its residual offset,
$\vdGresFixedFour\pm\verelOlsFour$, has
$p\vsimNtwopresFour$ under N1, $p=\vsimNthreeepresFourNum$--$\vsimNthreebpresFourNum$
under N2, and $p\vsimNonepresFour$ under N3 (Table~\ref{tab:sims}). The Kolmogorov--Smirnov test
gives $p_{\rm null}\vpksFour$. The difference arises because the test weights
all bins equally: the unweighted mean offset is $\vdGunwFour$, carried by
many trough bins with large index errors, whereas the inverse-variance mean is
dominated by a few bright bins and has a broader null distribution. Those
poorly measured bins are also the most affected by the coupling and by the TS
selection, and we do not interpret the Kolmogorov--Smirnov result.

\subsection{Stability under analysis choices}
\label{sec:robust}

The results are stable under the analysis choices tested in
Appendix~\ref{sec:checks}: the TS threshold (4 to 16 in 30\,d bins and 4
to 25 in 7\,d bins), the SSA window, the period within its peak width or at
the literature value, the half-width of the windows at fixed period and epoch,
and the ephemeris. The fixed-index and TS coefficients are negative in
every configuration for both sources. Over the selected monthly checks
listed in Appendix~\ref{sec:checks}, $\Delta\Gamma$ of \sfive\ ranges from
$\vsysdGMinFive$ to $\vsysdGMaxFive$, each with a bootstrap uncertainty of
$\vsysEMinFive$--$\vsysEMaxFive$, and the residual from $\vsysResMinFive$ to
$\vsysResMaxFive$. These ranges measure the dependence on analysis choices,
not an independent uncertainty, and are shown in Fig.~\ref{fig:sims}. For
\sfour\ $\Delta\Gamma$ ranges from $\vsysdGMinFour$ to $\vsysdGMaxFour$
and weakens with stricter cuts, which confirms that it is not constrained.

\section{Discussion}
\label{sec:disc}

\subsection{Spectral response of the candidate maxima}
\label{sec:established}

For \sfive, two results do not depend on the periodicity. The source is
harder when brighter with all the brightness variables, including the
free-index flux, whose coupling acts in the opposite direction, and its index
is harder in the maximum half of the candidate cycle than in the minimum half
by the amount that its flux--index relation predicts, with a residual offset
consistent with zero for the reference relation and for the alternative
forms we tested. The maxima of the candidate cycle therefore show no
additional mean index contrast beyond that expected from their flux, and no
additional spectral component synchronized with the candidate
period is required. If the periodicity is not real, this reduces to a
harder-when-brighter relation whose recurrent high states share the spectral
response of the other bright states.

For \sfour\ the offset is consistent both with zero and with the
harder-when-brighter prediction. The separation between the hypotheses of
Table~\ref{tab:expect} grows with the amplitude of the periodic modulation,
and the candidate modulation of \sfour\ is weaker than that of \sfive\
($A_{\rm frac}=\vAfracFour$ against $\vAfracFive$), its index uncertainties
are larger, and its light curve is dominated by a single outburst in 2014. We
draw no physical conclusion from its phase profile, beyond noting that its
flux--index coefficients have the same sign as those of \sfive.

\subsection{Implications for the modulation mechanism}
\label{sec:mechanism}

This subsection assumes that the candidate periodicity of \sfive\ is real.
Table~\ref{tab:expect} lists the signs that each mechanism predicts, and the
simulations of Sect.~\ref{sec:sims} quantify all but the last one.

\paragraph{Achromatic Doppler modulation of a power law.} A pure change of
$\delta$ acting on a comoving power law rescales the flux without changing
the index, and the index then tracks only the stochastic flux, which is not
locked to the phase. The flux--index relation fitted to all bins mixes the
steep stochastic response with the flat periodic one, and removing it
overcorrects the modulated flux. This is why N1 predicts a positive residual,
the largest departure from the observed value among the simulated
hypotheses.

\paragraph{Doppler modulation of a curved spectrum.} A change of $\delta$
shifts a curved spectrum in energy, and for a log-parabola the local index
at a fixed observed energy changes by
$-2b\ln(\delta_{\rm pk}/\delta_{\rm tr})$ (Eq.~\ref{eq:lp}). \citet{cerruti2027} explain the harder-when-brighter behavior of \sfive\
within their precessing-jet model in this way, as the EC peak moving toward
the LAT band. The 4FGL-DR4 curvature of \sfive\ is
$b=\vdrfourBFive\pm\vedrfourBFive$, a dedicated fit of the 2008--2022 LAT
spectrum gives $0.10\pm0.01$ \citep{kun2022}, and state-resolved fits give
0.04--0.13 \citep{ahanger2026}. The ratios of the mean fluxes in the two windows are $\vFratioFive\pm\veFratioFive$
(free-index) and $\vFratioFixedFive\pm\veFratioFixedFive$ (fixed-index). With the Doppler exponents
of Sect.~\ref{sec:sims}, $p=2+\bar\Gamma$ and $2+2\bar\Gamma$ for the mean index
$\bar\Gamma=\vmeanGFive$, they imply effective window-averaged Doppler-factor ratios
$\delta_{\rm pk}/\delta_{\rm tr}=(F_{\rm pk}/F_{\rm tr})^{1/p}$ of
$\vdratioMinFive$--$\vdratioMaxFive$. In the precession fit of
\citet{cerruti2027}, $\delta$ varies between 14.4 and 21.1 for a bulk Lorentz
factor of 15, the value those authors show as typical of FSRQs among eight
values between 5 and 22.5 whose fits to the light curve have log-evidences
spanning 3.61.
The Doppler factors depend on the bulk Lorentz factor, but their ratio, which
is what enters Eq.~(\ref{eq:lp}), hardly does: from the inclination and
precession angles of the eight fits we obtain
$\delta_{\rm max}/\delta_{\rm min}=1.42$--1.47. Our window-averaged ratios are
lower than these extrema, as expected for averages over half cycles; a
quantitative comparison would require averaging the model over the same
windows.
Our effective half-cycle ratios imply $\Delta\Gamma$ between $\vcurvPredMinFive$ and
$\vcurvPredMaxFive$ for the catalog curvature, and between
$\vcurvPredKunMinFive$ and $\vcurvPredKunMaxFive$ for $b=0.10$, one third to
one half of the observed offset; reproducing the full offset from the curvature shift alone
would imply $b\simeq\vbReqMinFive$--$\vbReqMaxFive$. In the simulations
(N2), which also include a stochastic relation, the residual has
$p=\vsimNthreeepresFiveNum$--$\vsimNthreebpresFiveNum$ for the DR4 curvature,
$p=\vsimKunNthreeepresFiveNum$--$\vsimKunNthreebpresFiveNum$ for $b=0.10$, and
$p=\vsimBqNthreeepresFiveNum$--$\vsimBqNthreebpresFiveNum$ for $b=0.25$
(Table~\ref{tab:sims}). With $b=0.25$ the simulated offsets,
$\vsimBqNthreebdGFive$ (SSC) and $\vsimBqNthreeedGFive$ (EC), and residuals,
$\vsimBqNthreebresFive\pm\vsimBqNthreebressdFive$ and
$\vsimBqNthreeeresFive\pm\vsimBqNthreeeressdFive$, give reference contrasts compatible with the observations. A Doppler modulation of a log-parabola therefore remains compatible with the
data in two cases: if the comoving spectrum in the high states is more
curved than the published fits, with $b=0.25$ used here for illustration, or if the
Doppler modulation is accompanied by an intrinsic change of the spectrum. We
do not quantify the second case.
These numbers depend on the adopted Doppler exponents and on the
representation of the spectrum by a single log-parabola, and are
illustrative. The LAT spectrum can be parametrized by a
log-parabola, but the curvature of the EC spectrum is not expected to be constant. Its
curvature is set by the high-energy cutoff of the electron distribution, by the
spectrum of the target photon field, and by the transition from the Thomson to
the Klein--Nishina regime, and it generally changes with energy. A local
curvature in the high states larger than the catalog value would therefore not
be unexpected, and the inferred $b$, about 0.2--0.3, should be read as the curvature in the
energy range that dominates the index fit. Because the LCR fits keep the
curvature at the catalog value, Eq.~(\ref{eq:lp}) gives the change of the
fitted slope only approximately for such a curvature. Energy-resolved light
curves would test the curvature-shift prediction directly, since the index
change must then be accompanied by a specific flux ratio between energy bands.

\paragraph{Differential boosting of two components.} For a soft
($\alpha\simeq1.5$) and a hard ($\alpha\simeq0.5$) component with the same
Doppler factor, the fluxes scale as $\delta^{4.5}$ and $\delta^{3.5}$
for SSC emission and as $\delta^{7}$ and $\delta^{5}$ for EC emission
\citep{dermer1995}. If both components follow the same change of
$\delta$, the soft one gains, and the source becomes softer at maximum, the
masking behavior invoked for the BL~Lac objects
\citep[e.g.,][DDM26]{ghisellini2005,raiteri2017}. This prediction rests on
assumptions that our data do not test. The two components may have different
Doppler factors, as in spine--sheath models \citep{ghisellini2005}, and the
outcome then depends on the ratio of the two Doppler factors and on how each
changes. The flux ratio of the components scales as
$F_{\rm s}/F_{\rm h}\propto\delta_{\rm s}^{p_{\rm s}}\delta_{\rm h}^{-p_{\rm h}}(E/E_{\rm ref})^{-(\alpha_{\rm s}-\alpha_{\rm h})}$,
where $p_{\rm s}$ and $p_{\rm h}$ are the Doppler exponents and $E_{\rm ref}$
is a reference energy, which makes the result depend on the band, and the indices of the components are not constrained independently. The
sign we measure in \sfive\ is opposite to the prediction of this specific
configuration. It does not exclude a geometric modulation in general, which
can produce a harder maximum through the curvature shift discussed above.

\paragraph{Intrinsic modulation.} A periodic modulation of particle injection,
acceleration, or of the dissipation distance relative to the external photon
fields \citep[e.g.,][]{sikora1994,kirk1998} would make the maxima episodes of enhanced
dissipation, with the same spectral response as stochastic flares. This
reproduces both statistics (N3) but is not uniquely required: any mechanism
that gives the periodic and stochastic components the same spectral response
does so. In a one-zone model, however, a change of the electron density at fixed
spectral shape and otherwise fixed conditions changes the SSC and EC
components differently, with an approximately quadratic
response of the SSC-dominated X-rays and a linear response of the EC gamma
rays. \citet{cerruti2027} found the X-ray variability of \sfive\ too weak for
this and used it to argue against density-driven long-term variability. A periodic
change of the dissipation distance relative to the external photon fields can
alter the seed photon field and needs a separate prediction, which our
gamma-ray data alone cannot test. A periodic driver, for instance a binary black hole acting through the
accretion rate or through jet precession \citep{kun2022,kun2024}, is one
possibility. The present data contain no evidence specific to a binary.

\subsection{Comparison with the BL~Lac objects}
\label{sec:context}

MD26 found no detectable phase dependence of the index of \pgs\ despite
chromatic stochastic variability. In \sfive\ the two reference statistics are
consistent with a shared response of the cycle and the stochastic
variability. Applied with the
same data selection, ephemeris convention, windows, and null to the two BL~Lac
objects, our phase statistic gives $\Delta\Gamma=\vBLpgsdG\pm\vBLpgsedG$
($p_{\rm null}\vBLpgsp$) for \pgs\ and $\vBLpksdG\pm\vBLpksedG$
($p_{\rm null}\vBLpksp$) for \pkstwo, and values between $\vBLdGmin$ and
$\vBLdGmax$ with the published periods and ephemeris. Their phase profiles therefore
show no detected phase dependence also under this statistic, as found by MD26
and DDM26,
and the contrast with \sfive\ does not depend on the method.

The masking picture rests on the assumptions listed in
Sect.~\ref{sec:intro} and is a working hypothesis based on two BL~Lac objects,
not an established result; we use it here as one of the expectations that the
data can test. In the geometric masking picture, a masked source is identified by a
softer-when-brighter flux--index relation, measured free of the flux--index
coupling, together with an achromatic phase profile, and FSRQs are expected to
be unmasked (DDM26;
\citealt{dominguez2026rnaas}). The FSRQ \sfive\ is harder when brighter, and the maxima of its candidate cycle are as hard as its stochastic relation predicts, as
expected for an unmasked source. The agreement is one of sign: harder-when-brighter
behavior in FSRQs is also expected in shock-in-jet models
\citep[e.g.,][]{kirk1998} and from the EC-peak shift discussed in
Sect.~\ref{sec:mechanism}. A masked state in an FSRQ during a period of weak
external photon fields would distinguish the masking picture from these
alternatives. The offset measured here, about 0.1 in the photon index between
the halves of the cycle, is a modest and persistent change, unlike the rare
episodes of extreme GeV hardening of \citet{dinesh2025}, which we do not test.

Since the flux--index coupling of free-index light curves acts in the
softer-when-brighter direction, a softer-when-brighter relation measured with the free-index flux alone is not
sufficient evidence of a masked state. It should be corrected for the coupling,
or at least accompanied by the fixed-index coefficient. The
phase-resolved part of the diagnostic, which concerns the index alone, is not
affected by the coupling.

\section{Summary and conclusions}
\label{sec:conc}

We have applied phase-resolved gamma-ray spectral analysis to the two FSRQs
with the strongest locally significant evidence for a year-scale gamma-ray
QPO, \sfive\ and \sfour, with candidate periods of about 3.2\,yr, using
17.9\,yr of LCR data. The aim was to test whether the spectral response
of the candidate cycle differs from that of the stochastic variability. Our conclusions are the
following.

\begin{enumerate}
\item The photon flux of free-index LCR light curves is coupled to the fitted
index and biases free-index flux--index correlations toward
softer-when-brighter values. Such correlations should be complemented at least
by the fixed-index flux, or checked using the differential flux at the
catalog pivot energy, computed from the free-index flux and index of each bin
and the fixed curvature.

\item \sfive\ is harder when brighter, even with the free-index flux
($\rho=\vrhoFreeFive$) and with the flux at the catalog pivot energy
($\rho=\vdecRhoFive$). For \sfour\ the sign is the same, but the free-index
coefficient is not significant; the flux at the catalog pivot energy
gives a negative correlation, but intrinsic hardening remains tentative.

\item In \sfive\ the index is harder in the maximum half of the candidate cycle
than in the minimum half by $\vdGFive\pm\vedGFive$, the offset implied by the
flux--index relation, with a residual offset of
$\vdGresFixedFive\pm\verelOlsFive$ that remains consistent with zero under all
the analysis choices tested. The maxima of the candidate
cycle show no additional index contrast beyond that of bright stochastic
states, whereas \pgs\ and \pkstwo\ show no detected phase dependence. For \sfour\ the offset is
not significant.

\item The sign agrees with the expectation that FSRQs are spectrally
unmasked (DDM26; \citealt{dominguez2026rnaas}), but shock-in-jet models and a
shift of the EC peak toward the LAT band predict the same sign.

\item If the candidate periodicity is real, a periodic component that
shares the spectral response of the stochastic variability can reproduce the
observed peak--trough index difference and the residual from the unweighted
flux--index fit, whereas an achromatic modulation of a power law would leave a
positive residual offset that is not observed. Such a component can arise from
an intrinsic modulation of dissipation or from a Doppler modulation of a
spectrum more curved in the LAT band than the catalog fit (an illustrative
$b\simeq0.2$--0.3), which the data do not distinguish. Among intrinsic
modulations, a periodic change of the dissipation distance remains open,
whereas a change of the electron density at fixed spectral shape is argued
against by the weak X-ray variability of the source \citep{cerruti2027}.
\end{enumerate}

Together with MD26 and DDM26, these results extend the phase-resolved spectral
diagnostic from two BL~Lac objects to two FSRQs. Energy-resolved light curves
and a phase-resolved likelihood analysis of the LAT photons can test whether
the spectral response of the candidate cycle of \sfive\ is geometric or
intrinsic, and the growing LAT baselines will allow the diagnostic to be
applied to more FSRQ candidates.

\section*{Data availability}
The light curves are available from the \lat\ Light Curve Repository
(\url{https://fermi.gsfc.nasa.gov/ssc/data/access/lat/LightCurveRepository/}).

\begin{acknowledgements}
A.~Dom{\'\i}nguez acknowledges support from MCIN/AEI under grant
PID2025-171816NB-I00. We acknowledge the use of public \lat\ data from the Light Curve
Repository hosted by the Fermi Science Support Center. The \lat\ Collaboration
acknowledges support for LAT development, operation, and data analysis from
NASA and DOE (United States), CEA/Irfu and IN2P3/CNRS (France), ASI and INFN
(Italy), MEXT, KEK, and JAXA (Japan), and the K.A.~Wallenberg Foundation, the
Swedish Research Council, and the National Space Board (Sweden). This work
made use of NumPy, SciPy, pandas, Astropy, and Matplotlib.
\end{acknowledgements}

\begin{appendix}
\section{Baseline removal and timing}
\label{sec:ssaapp}

\begin{figure*}
\centering
\includegraphics[width=17cm]{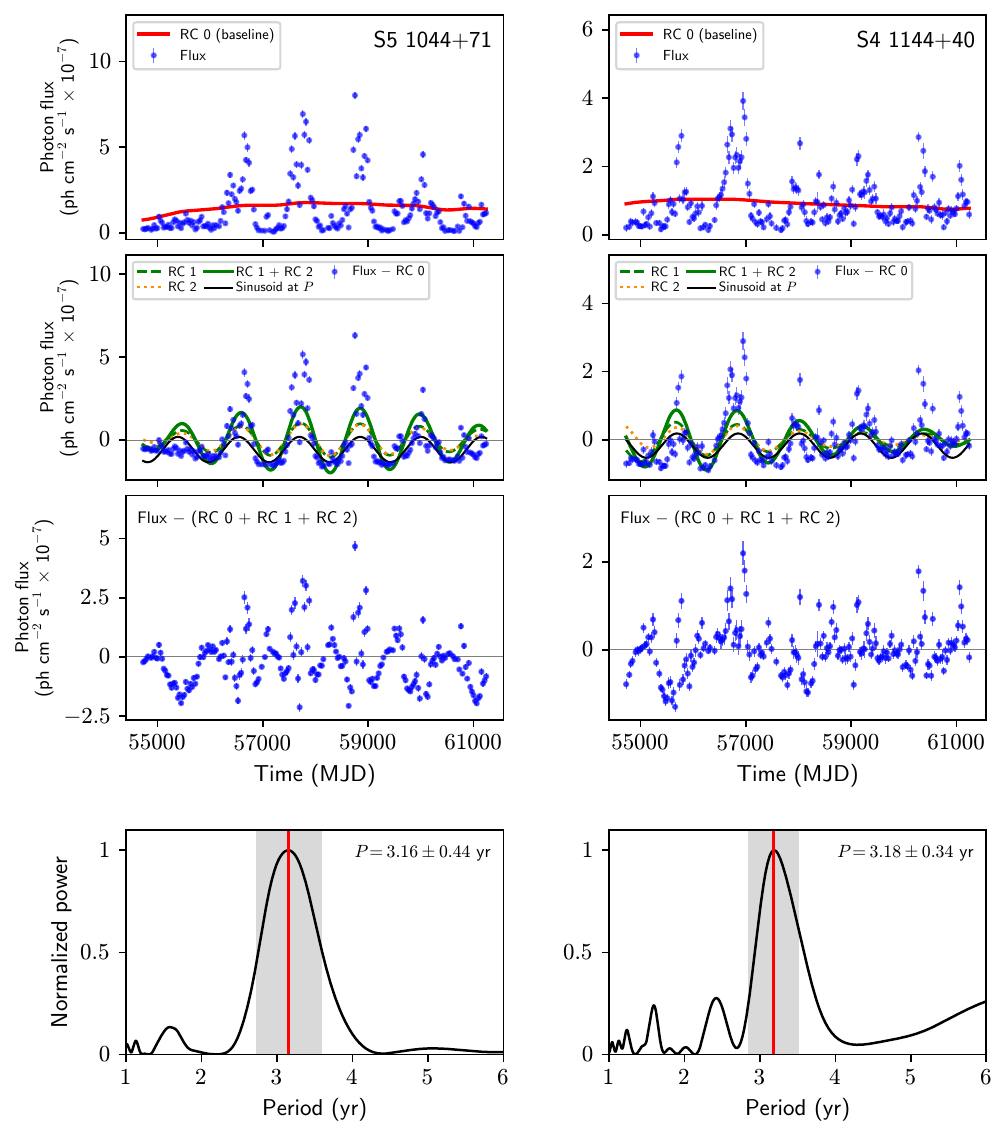}
\caption{SSA decomposition and timing of \sfive\ (left) and \sfour\ (right),
30\,d fixed-index light curves with ${\rm TS}\geq4$. First row: flux with the
baseline RC\,0. Second row: flux minus RC\,0, with RC\,1, RC\,2, their sum, and
the weighted sinusoid at the period $P$ used for the ephemeris. Third row:
residuals after subtraction of RC\,0--2. Bottom: Lomb--Scargle periodogram of
the detrended light curve, normalized to its peak; the red line marks $P$ and
the gray band its half width at half maximum.}
\label{fig:ssa}
\end{figure*}

Figure~\ref{fig:ssa} shows the SSA decomposition of the fixed-index light
curves (Sect.~\ref{sec:ssa}) and the Lomb--Scargle periodograms
(Sect.~\ref{sec:timing}). The leading component, RC\,0, carries the secular
baseline. RC\,1 and RC\,2 have nearly equal singular values and timescales of
3.0--3.6\,yr, as expected for the two components of one oscillation; their sum
follows the recurrent maxima, and so does the weighted sinusoid at the
periodogram peak that defines the ephemeris. The residuals after subtraction
of RC\,0--2 contain the stochastic variability, including the individual
flares and, for \sfour, part of the 2014 outburst.

\section{Stability and additional checks}
\label{sec:checks}

\begin{figure*}
\centering
\includegraphics[width=17cm]{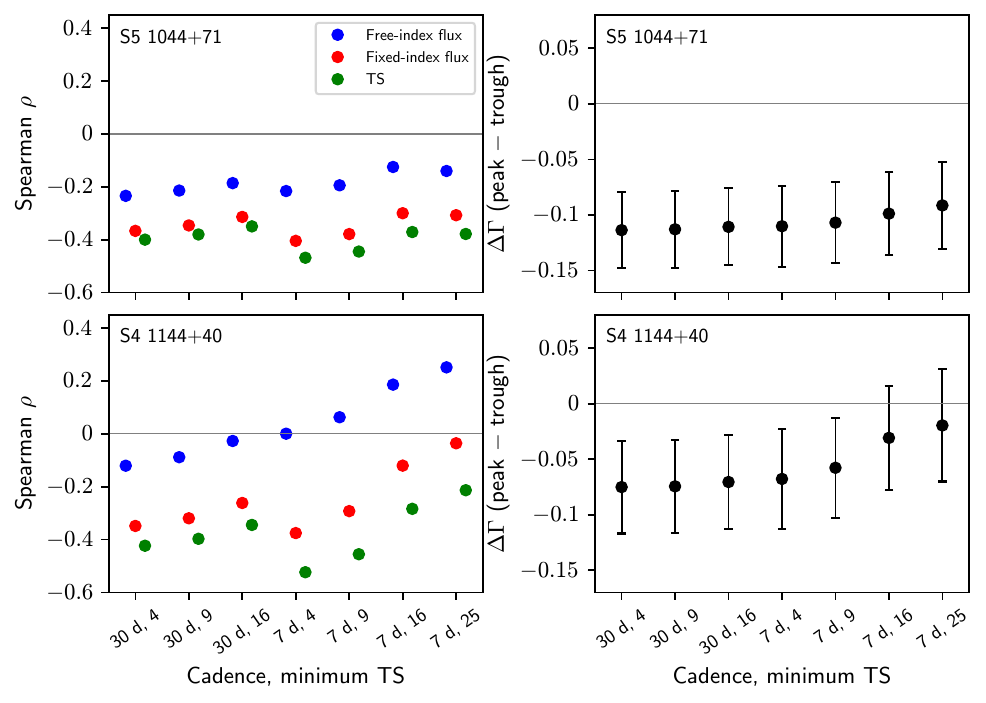}
\caption{Stability under cadence and TS threshold for \sfive\ (top) and \sfour\
(bottom). Left: Spearman coefficient between the photon index and the
free-index flux (blue), the fixed-index flux (red), and the fixed-index TS
(green). Right: peak--trough index difference with $\pm2\sigma$ formal errors.
The configurations share most of their bins and are not independent
measurements.}
\label{fig:robust}
\end{figure*}

Table~\ref{tab:robust} and Fig.~\ref{fig:robust} show the statistics for TS
thresholds of 4, 9, and 16 in 30\,d bins and of 4 to 25 in 7\,d bins. These
configurations share most of their photons and test the stability of the
coefficients; they are not independent significance determinations. The
fixed-index and TS coefficients are negative in every configuration for both
sources. For \sfive\ the phase offset lies between $\vdGminFive$ and
$\vdGmaxFive$ (bootstrap uncertainties of about $\veTSMaxFive$). It is also
stable under changes of the SSA window ($\Delta\Gamma=\vdGLloFive\pm\veLdgloFive$
and $\vdGLhiFive\pm\veLdghiFive$ for $L=0.3N$ and $0.5N$). Setting the period anywhere within
its peak width or at the literature value, with window half-widths between 0.20
and 0.30, gives values between $\vdGPminFive$ and $\vdGPmaxFive$
(uncertainties $\vePerMinFive$--$\vePerMaxFive$); the effect of the
half-width alone, at fixed period, is given below. The sign of
$\Delta\Gamma$ is the same for all these half-widths, although its magnitude
changes. For \sfour\ the offset ranges from
$\vdGPminFour$ to $\vdGPmaxFour$ under the same changes (uncertainties
$\vePerMinFour$--$\vePerMaxFour$), and it weakens with
stricter cuts, which confirms that it is not constrained.

\begin{table}[!hb]
\caption{Robustness to cadence and TS threshold.}
\label{tab:robust}
\centering
\small
\setlength{\tabcolsep}{2.5pt}
\begin{tabular}{lcccccccc}
\hline\hline
Source & $\Delta t$ & TS$_{\min}$ & $N$ & $\rho_{\rm free}$ & $\rho_{\rm fixed}$ & $\rho_{\rm TS}$ & $\Delta\Gamma$ & $p_{\rm null}$ \\
 & (d) & & & & & & & \\
\hline
S5 1044+71 & 30 & 4 & 188 & $-$0.23 & $-$0.37 & $-$0.40 & $-0.11$ & 0.011 \\
 & 30 & 9 & 186 & $-$0.21 & $-$0.35 & $-$0.38 & $-0.11$ & 0.022 \\
 & 30 & 16 & 183 & $-$0.19 & $-$0.31 & $-$0.35 & $-0.11$ & 0.019 \\
 & 7 & 4 & 572 & $-$0.22 & $-$0.40 & $-$0.47 & $-0.11$ & 0.004 \\
 & 7 & 9 & 563 & $-$0.19 & $-$0.38 & $-$0.44 & $-0.11$ & 0.006 \\
 & 7 & 16 & 527 & $-$0.12 & $-$0.30 & $-$0.37 & $-0.10$ & 0.0075 \\
 & 7 & 25 & 469 & $-$0.14 & $-$0.31 & $-$0.38 & $-0.09$ & 0.026 \\
\hline
S4 1144+40 & 30 & 4 & 198 & $-$0.12 & $-$0.35 & $-$0.42 & $-0.08$ & 0.077 \\
 & 30 & 9 & 195 & $-$0.09 & $-$0.32 & $-$0.40 & $-0.07$ & 0.15 \\
 & 30 & 16 & 188 & $-$0.03 & $-$0.26 & $-$0.34 & $-0.07$ & 0.098 \\
 & 7 & 4 & 536 & 0.00 & $-$0.38 & $-$0.52 & $-0.07$ & 0.061 \\
 & 7 & 9 & 511 & 0.06 & $-$0.29 & $-$0.46 & $-0.06$ & 0.083 \\
 & 7 & 16 & 434 & 0.19 & $-$0.12 & $-$0.28 & $-0.03$ & 0.41 \\
 & 7 & 25 & 353 & 0.25 & $-$0.04 & $-$0.21 & $-0.02$ & 0.64 \\
\hline
\end{tabular}
\tablefoot{Spearman coefficients of the photon index with the free-index flux, the fixed-index flux, and the fixed-index TS, and the peak--trough index difference, for the screening of Sect.~\ref{sec:lcr} applied at each TS threshold (in both fits). The ephemeris is that of Table~\ref{tab:timing} throughout. Null probabilities use $10^4$ realizations for the reference configuration and $2\times10^3$ otherwise.}
\end{table}

\paragraph{Window half-width, SSA window, and range over analysis choices.}
With the period and epoch fixed, peak half-widths of 0.15, 0.20, 0.30, and
0.35 give $\Delta\Gamma=\vwinaFive\pm\vewinaFive$, $\vwinbFive\pm\vewinbFive$,
$\vwincFive\pm\vewincFive$, and $\vwindFive\pm\vewindFive$ for \sfive,
compared with $\vdGFive\pm\vedGFive$ for 0.25, and residual offsets between
$\vwinResMinFive$ and $\vwinResMaxFive$. The magnitude of the offset generally decreases
above a half-width of 0.20, as intermediate phases enter the peak window, but
the sign remains negative. Since the trough window is always the complement, each
half-width compares the peak window with the rest of the cycle.
With $L=0.3N$ and $0.5N$ ($L=\vLLloFive$ and $\vLLhiFive$), RC\,1 and RC\,2
remain the oscillatory pair, the period becomes $\vLPloFive$ and
$\vLPhiFive$\,yr, and $\Delta\Gamma=\vLdgloFive\pm\veLdgloFive$ and
$\vLdghiFive\pm\veLdghiFive$, with residuals $\vLresloFive\pm\veLresloFive$ and
$\vLreshiFive\pm\veLreshiFive$. For \sfour\ the same windows give periods
of $\vLPloFour$ and $\vLPhiFour$\,yr, $\Delta\Gamma=\vLdgloFour\pm\veLdgloFour$
and $\vLdghiFour\pm\veLdghiFour$, and residuals
$\vLresloFour\pm\veLresloFour$ and $\vLreshiFour\pm\veLreshiFour$. Over the
monthly sensitivity checks (periods within the peak width or at the
literature value with half-widths of 0.20--0.30, the alternative ephemerides,
the SSA windows, TS thresholds of 9 and 16, and, for the residual, the
alternative forms of the flux--index relation), $\Delta\Gamma$ of \sfive\
ranges from
$\vsysdGMinFive$ to $\vsysdGMaxFive$, each with a bootstrap uncertainty of
$\vsysEMinFive$--$\vsysEMaxFive$, and the residual from $\vsysResMinFive$ to
$\vsysResMaxFive$. These configurations share most of their data, and the
ranges measure the dependence on analysis choices, not an independent
uncertainty; they are shown in Fig.~\ref{fig:sims} and summarized in Sect.~\ref{sec:robust}.

\begin{table*}
\caption{Additional checks of the phase offset (30\,d).}
\label{tab:checks}
\centering
\footnotesize
\setlength{\tabcolsep}{3pt}
\begin{tabular}{lcccccc}
\hline\hline
Source & Ephemerides & Cross-valid. & $p_{\rm null}$, $k=1$--12 & Relaxed selection & Neighbor removed & Curvature (DR4) \\
\hline
S5 1044+71 & $-0.12$ to $-0.11$ & $-0.07$ / $-0.15$ & 0.0004--0.012 & $-0.11$ & $-0.16$ to $-0.09$ & $-0.03$ to $-0.05$ \\
S4 1144+40 & $-0.08$ to $-0.05$ & $-0.08$ / $-0.04$ & 0.023--0.126 & $-0.07$ & $-0.09$ to $-0.02$ & $-0.01$ to $-0.02$ \\
\hline
\end{tabular}
\tablefoot{Columns give $\Delta\Gamma$ unless stated otherwise. ``Ephemerides'': range over phases defined from the fixed-index flux (reference), the free-index flux, the fixed-index TS, the maximum of the SSA oscillatory pair, and the literature period with refitted epoch. ``Cross-valid.'': ephemeris (epoch) fitted on the first half of the light curve and $\Delta\Gamma$ measured on the second half, and vice versa. ``$p_{\rm null}$'': range of the block-shuffle null probability of $\Delta\Gamma$ for block lengths from 1 to 12 bins. ``Relaxed selection'': all free-index fits with ${\rm TS}\geq1$, ${\rm TS}\geq4$ in the free-index fit only, and no flux-error criterion. ``Neighbor removed'': range of $\Delta\Gamma$ after removing a linear dependence of the target index on the flux of each LCR source within $8\degr$. ``Curvature'': offset predicted by a Doppler shift of the 4FGL-DR4 log-parabola for the SSC and EC Doppler laws and the free- and fixed-index flux ratios.}
\end{table*}

\begin{figure*}
\centering
\includegraphics[width=17cm]{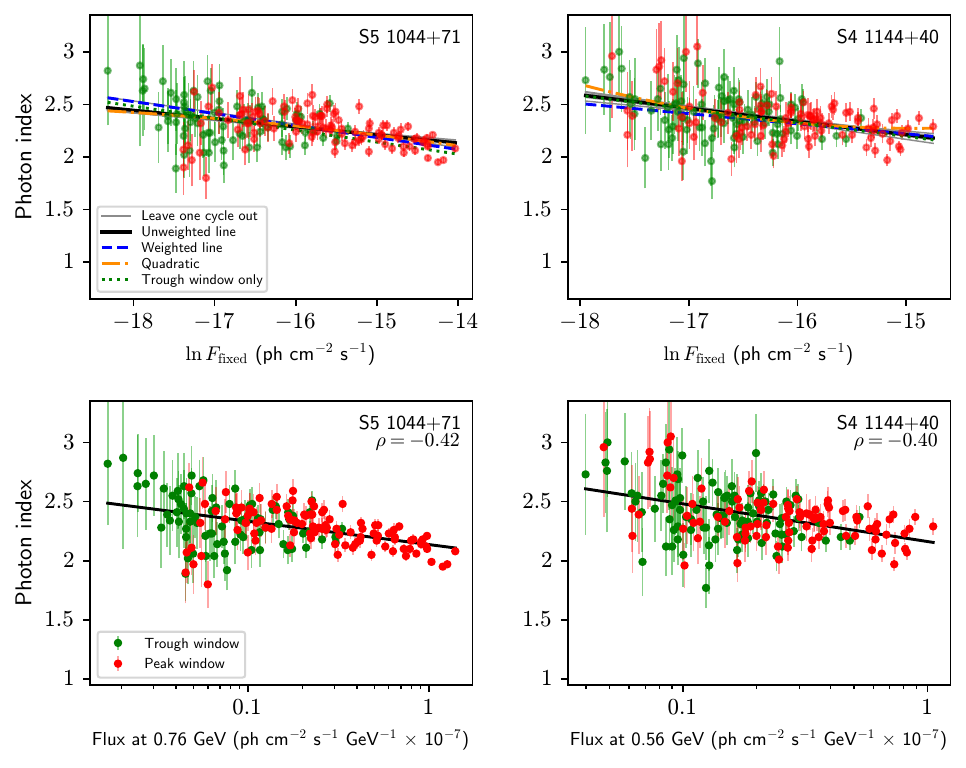}
\caption{Forms of the flux--index relation. Top: photon index versus
$\ln\Ffix$ with the unweighted line used in the reference analysis, a weighted
line, a quadratic, a line fitted to the trough window alone, and the lines
fitted with each cycle left out (gray). Bottom: photon index versus the
differential flux at the 4FGL-DR4 pivot energy, Eq.~(\ref{eq:fe}), with the
unweighted line. Red and green points are bins in the peak and trough windows.
The residual offsets for each form are given for \sfive\ in Sect.~\ref{sec:res_phase}.}
\label{fig:altfits}
\end{figure*}

Table~\ref{tab:checks} collects further checks of the phase offset.
Figure~\ref{fig:altfits} shows the alternative forms of the flux--index
relation of Sect.~\ref{sec:stats} and the relation with the flux at the
catalog decorrelation energy.

\paragraph{Independence of the ephemeris.} Defining the phase from the
free-index flux, from the fixed-index TS, from the maximum of the smooth SSA
oscillatory pair (which carries no bin-level spectral information), or from
the literature period with a refitted epoch gives $\Delta\Gamma$ between
$\vephMinFive$ and $\vephMaxFive$ (uncertainties $\veEphMinFive$--$\veEphMaxFive$). When the epoch is fitted on one half of the
light curve (with the period and the SSA baseline from the full light
curve) and the offset is measured on the other half, the two halves give
$\vcvAFive\pm\vecvAFive$ and $\vcvBFive\pm\vecvBFive$, and the two epochs differ from the reference by at
most $\vcvShiftFive$ in phase. The offset is therefore not produced by the
spectral information contained in the observable used for the ephemeris. Since the
LCR does not provide energy-resolved light curves, an ephemeris from a fixed
energy band is not available within this analysis.

\paragraph{Block length.} The integrated autocorrelation time is $\vtauGFive$
bins for the index and $\vtauFFive$ bins for the log-flux of \sfive. For block
lengths from 1 to 12 bins the block-shuffle probability of $\Delta\Gamma$
ranges from $\vpkMinFive$ to $\vpkMaxFive$ and the bootstrap uncertainty from
$\vekMinFive$ to $\vekMaxFive$; the reference values ($k=6$) lie at the
conservative end.

\paragraph{Censoring.} All $\vbinsPkFive$ bins of the peak window of \sfive\
pass the selection, against $\vkeptTrFive$ of the $\vbinsTrFive$ trough bins.
If the selection preferentially retained hard fits among faint trough bins, it
would make the trough harder and reduce $|\Delta\Gamma|$. Relaxing the
selection to all free-index fits with ${\rm TS}\geq1$ ($\vrelNallFive$ bins),
to ${\rm TS}\geq4$ in the free-index fit only, or dropping the flux-error
criterion gives $\vrelMaxFive$ in all three cases (uncertainties
$\veRelMinFive$--$\veRelMaxFive$). Trough bins with
$\sigma_\Gamma>0.3$ carry $\vwPoorFive$\% of the trough weight. The selection is
also part of the end-to-end simulations.

\paragraph{Neighboring sources.} The LCR keeps the spectral parameters of
neighboring sources fixed. There are $\vnNbFive$ LCR sources within $8\degr$ of
\sfive; the nearest is \vnbNearNameFive\ at $\vnbNearSepFive\degr$, with a median
flux $\vnbNearRatioFive$ times that of the target, and the brightest relative
to the target is \vnbBrightNameFive\ at $\vnbBrightSepFive\degr$
($\vnbBrightRatioFive$). The Spearman coefficient between any neighbor flux and
the target index is at most $\vnbRhoMaxFive$ in absolute value, and removing a
linear dependence of the target index on each neighbor flux in turn gives
$\Delta\Gamma$ between $\vnbdGMinFive$ and $\vnbdGMaxFive$ (uncertainties
$\veNbMinFive$--$\veNbMaxFive$, larger for the neighbors with fewer detected
bins). The sign of the offset persists after each neighbor
regression.

\section{Validation of the simulations}
\label{sec:valid}

\paragraph{Doppler shift of a log-parabola.} The coefficient $k$ of N2 (Sect.~\ref{sec:sims}) follows from a comoving log-parabola,
$dN/dE\propto(E/E_0)^{-a-b\ln(E/E_0)}$ \citep{massaro2004}, whose local photon
index $\Gamma(E)=-{\rm d}\ln(dN/dE)/{\rm d}\ln E=a+2b\ln(E/E_0)$ rises with
energy. A Doppler factor $\delta$ maps comoving to observed energies as
$E=\delta E'/(1+z)$, and the observed spectrum is the comoving one shifted by
$\ln[\delta/(1+z)]$ in $\ln E$ and multiplied by a power of $\delta$. At a fixed
observed energy the local index is $a+2b\ln[(1+z)E/(\delta E_0)]$, and between
Doppler factors $\delta_1$ and $\delta_2$ it changes by Eq.~(\ref{eq:lp}),
the same at every energy; the redshift factor cancels. We approximate the
change of the photon flux in a fixed band by $\delta^p$, using the power-law
exponents at the mean index:
$p=2+\Gamma$ for SSC and $2+2\Gamma$ for EC emission, the photon-flux forms
of $\delta^{3+\alpha}$ and $\delta^{4+2\alpha}$ with $\alpha=\Gamma-1$
\citep{dermer1995}. A periodic component
$\Delta\ln F_{\rm QPO}=p\,\Delta\ln\delta$ therefore changes the index by
$-(2b/p)\,\Delta\ln F_{\rm QPO}$, which gives $k$. The LCR fits keep the curvature
fixed (Sect.~\ref{sec:lcr}). Equation~(\ref{eq:lp}) is exact for the local
index of a rigidly shifted log-parabola, and for the model slope of the LCR
fit when the true and fitted curvatures agree. Otherwise, as for the 4FGL-DR4
curvatures used in N2, which differ slightly from the fixed 4FGL-DR2 values,
and for the larger values considered in Sect.~\ref{sec:mechanism}, we use it as an approximation to the
fitted response.

The log-flux of the stochastic component is generated with the method of
\citet{timmer1995} from a power-law spectrum whose slope and variance are
fitted to the residuals of the observed log-flux (slope $\vmodAlphaFive$ and
standard deviation $\vmodSdFive$ for \sfive). The measured fixed-index flux
adds Gaussian noise with the observed dependence of the fractional flux error
on flux. The TS and the index uncertainty are drawn from log-linear fits to
their observed dependence on flux, including the observed scatter about those
fits, and the measured index is the intrinsic one plus Gaussian noise of that
uncertainty. The simulated measurement contains no within-bin covariance
between flux and index; the coupling of Sect.~\ref{sec:degeneracy} acts on the
free-index flux, which the simulations do not use.

\begin{table*}
\caption{Sensitivity of the residual test for \sfive\ to the stochastic-noise and measurement models.}
\label{tab:valid}
\centering
\small
\setlength{\tabcolsep}{4pt}
\begin{tabular}{lccccccc}
\hline\hline
Simulation model & Residual, N1 & $p$, N1 & Residual, N3 & $p$, N3 & $N_{\rm bins}$ & $\tilde\sigma_\Gamma$ & ${\rm sd}(\Gamma)$ \\
\hline
Reference (power law, $\alpha=0.81$) & $0.09\pm0.03$ & 0.0006 & $0.00\pm0.02$ & 0.31 & 216 & 0.09 & 0.15 \\
Power law, $\alpha-0.5$ & $0.09\pm0.03$ & 0.001 & $0.00\pm0.02$ & 0.29 & 216 & 0.09 & 0.15 \\
Power law, $\alpha+0.5$ & $0.09\pm0.03$ & 0.0035 & $0.00\pm0.02$ & 0.31 & 217 & 0.09 & 0.15 \\
Damped random walk, $\tau=0.5$\,yr & $0.08\pm0.04$ & 0.0085 & $0.00\pm0.02$ & 0.31 & 217 & 0.09 & 0.15 \\
Damped random walk, $\tau=2$\,yr & $0.09\pm0.03$ & 0.009 & $0.00\pm0.02$ & 0.30 & 217 & 0.09 & 0.15 \\
Idealized measurement & $0.09\pm0.02$ & $<3\times10^{-4}$ & $0.00\pm0.01$ & 0.22 & 217 & 0.12 & 0.14 \\
Index errors $\times1.39$ (observed median) & $0.09\pm0.03$ & 0.0032 & $0.00\pm0.02$ & 0.36 & 216 & 0.12 & 0.20 \\
Observed & $-0.01$ & & & & 188 & 0.12 & 0.19 \\
\hline
\end{tabular}
\tablefoot{Residual peak--trough offset after removing the fitted flux--index line (mean and standard deviation over the realizations) and its one-sided lower-tail probability at the observed value (an upper limit means that no realization lies at or below it), for hypotheses N1 and N3 (Sect.~\ref{sec:sims}). Each variant is recalibrated to target the observed fixed-index slope; the reference uses $10^4$ realizations and the variants $4\times10^3$. The power-law variants change the slope $\alpha$ of the stochastic power spectrum by $\pm0.5$; the damped random walks replace it with a power spectrum that is flat below $1/(2\pi\tau)$ and steepens to $\nu^{-2}$ above it; the idealized measurement uses homoscedastic index errors at the observed median and no TS or flux-error selection; the last variant multiplies the simulated index errors so that their median over the selected bins equals the observed one. The last three columns compare the simulated (N1, median over realizations) and observed number of selected bins, median index error, and standard deviation of the index.}
\end{table*}
\begin{table*}
\caption{End-to-end simulations of the phase test (30\,d bins, simplified selection).}
\label{tab:sims}
\centering
\small
\setlength{\tabcolsep}{4pt}
\begin{tabular}{llcccc}
\hline\hline
Source & Hypothesis & $\Delta\Gamma$ (sim.) & $p(\leq\Delta\Gamma_{\rm obs})$ & Residual (sim.) & $p(\leq{\rm res}_{\rm obs})$ [95\% interval] \\
\hline
S5 1044+71 & N0: achromatic, no relation & $0.00\pm0.02$ & $<2\times10^{-4}$ & $0.00\pm0.02$ & 0.30 [0.29, 0.31] \\
 & N1: achromatic + stochastic relation & $-0.01\pm0.04$ & 0.010 & $0.09\pm0.03$ & 0.0006 [0.00016, 0.0012] \\
 & N2, DR4 $b$ (SSC) + stochastic & $-0.05\pm0.03$ & 0.042 & $0.04\pm0.02$ & 0.011 [0.0093, 0.014] \\
 & N2, DR4 $b$ (EC) + stochastic & $-0.04\pm0.04$ & 0.022 & $0.06\pm0.02$ & 0.0063 [0.0048, 0.0079] \\
 & N2, $b=0.10$ (SSC) + stochastic & $-0.06\pm0.03$ & 0.058 & $0.04\pm0.02$ & 0.018 [0.016, 0.021] \\
 & N2, $b=0.10$ (EC) + stochastic & $-0.04\pm0.04$ & 0.026 & $0.05\pm0.02$ & 0.0077 [0.006, 0.0095] \\
 & N2, $b=0.25$ (SSC) + stochastic & $-0.14\pm0.02$ & 0.94 & $-0.04\pm0.02$ & 0.94 [0.94, 0.95] \\
 & N2, $b=0.25$ (EC) + stochastic & $-0.10\pm0.02$ & 0.22 & $0.00\pm0.02$ & 0.27 [0.26, 0.28] \\
 & N3: same response as stochastic & $-0.10\pm0.02$ & 0.28 & $0.00\pm0.02$ & 0.31 [0.3, 0.32] \\
\hline
S4 1144+40 & N0: achromatic, no relation & $0.00\pm0.02$ & $<2\times10^{-4}$ & $0.00\pm0.02$ & 0.80 [0.79, 0.81] \\
 & N1: achromatic + stochastic relation & $-0.02\pm0.04$ & 0.088 & $0.07\pm0.03$ & 0.049 [0.044, 0.053] \\
 & N2, DR4 $b$ (SSC) + stochastic & $-0.04\pm0.04$ & 0.16 & $0.05\pm0.03$ & 0.11 [0.1, 0.12] \\
 & N2, DR4 $b$ (EC) + stochastic & $-0.03\pm0.04$ & 0.13 & $0.06\pm0.03$ & 0.078 [0.073, 0.083] \\
 & N3: same response as stochastic & $-0.09\pm0.03$ & 0.72 & $-0.01\pm0.02$ & 0.90 [0.9, 0.91] \\
\hline
\end{tabular}
\tablefoot{Mean and standard deviation over the $N=10^4$ realizations of the full pipeline (Sect.~\ref{sec:sims}): stochastic red-noise log-flux with the observed slope and variance, a sinusoidal periodic component with the observed amplitude and period at a random epoch, the observed secular baseline, per-bin measurement noise, a simplified TS, flux-error, and index-error selection, SSA detrending, period search, ephemeris, and the peak/trough comparison. In N1, N2, and N3, the intrinsic flux--index slope is calibrated to target the observed fixed-index slope; the mean simulated slope matches it (within $\vcalDevFive$ for \sfive\ and $\vcalDevFour$ for \sfour). The residual is $\Delta\Gamma$ after removing the fitted linear dependence of $\Gamma$ on $\ln\Ffix$. The probabilities are empirical one-sided tail fractions, $(k+1)/(N+1)$ with $k$ the number of realizations at or below the observed value; the bracket gives the 95\% Clopper--Pearson interval of the residual tail probability. They are lower-tail probabilities of each statistic under each hypothesis, not probabilities of the hypotheses ($\Delta\Gamma_{\rm obs}=\vdGFive$ and $\vdGFour$; residuals $\vdGresFixedFive$ and $\vdGresFixedFour$). The N2 hypotheses use the 4FGL-DR4 log-parabola curvature of each source and, for \sfive, also $b=0.10$ \citep{kun2022} and $b=0.25$, an illustrative curvature within the range inferred if the entire contrast is Doppler driven (Sect.~\ref{sec:mechanism}).}
\end{table*}

Table~\ref{tab:valid} compares, for \sfive, the residual test under N1 and N3
for the reference model and for variants of the stochastic-noise and
measurement models, each recalibrated to the observed fixed-index slope. In
every case N3 gives a residual consistent with zero and N1 a positive residual.
The reference model is slightly brighter than the data: it selects more bins
and has a smaller median index uncertainty and index dispersion (last three
columns). Two variants address this difference: the idealized measurement replaces the
heteroscedastic errors and the selection by homoscedastic errors at the
observed median, and the last variant scales the simulated errors so that
their median equals the observed one. The comparison holds in both.

\begin{figure*}
\centering
\includegraphics[width=17cm]{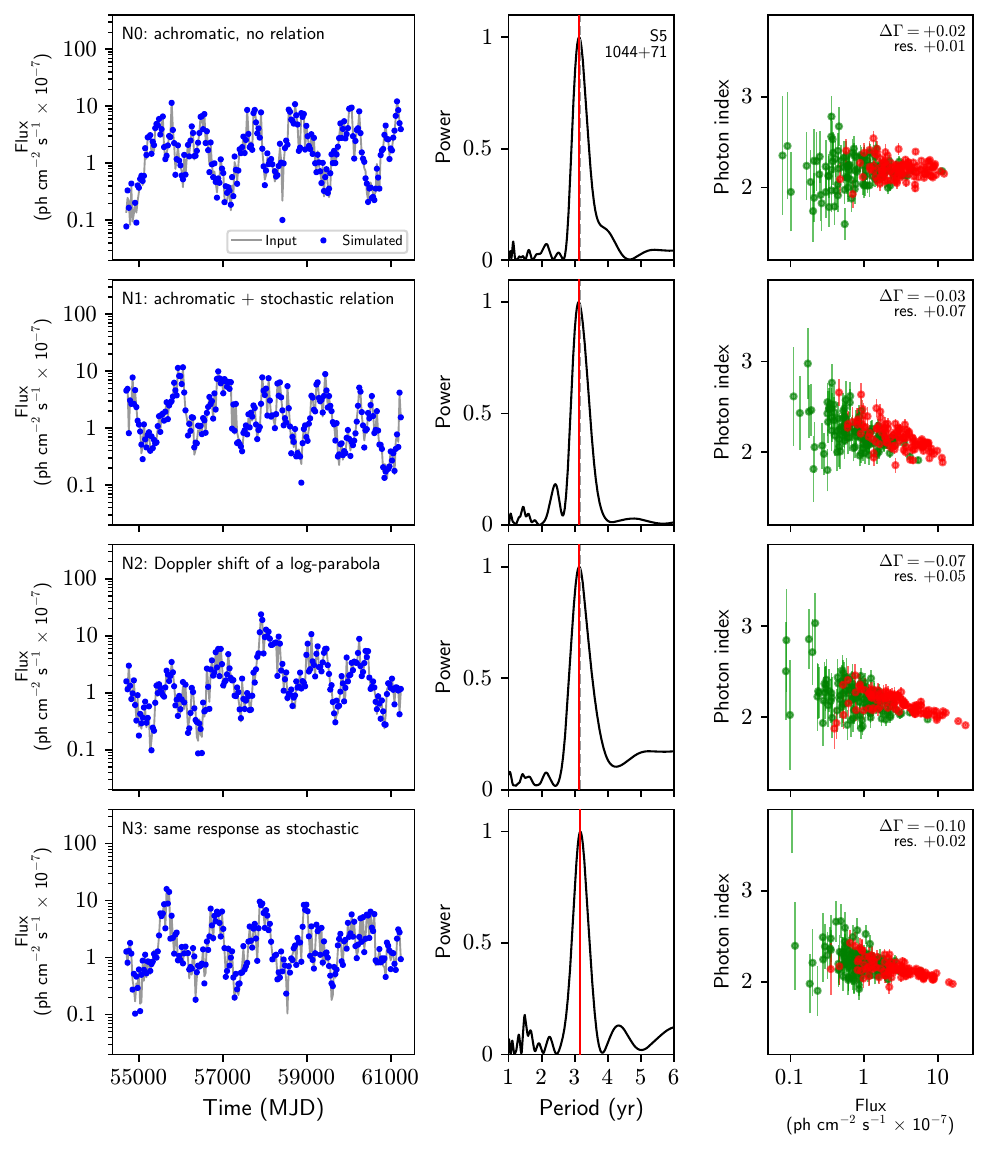}
\caption{One realization of each simulated hypothesis for \sfive\ (rows, N0 to
N3). Left: input flux of Eq.~(\ref{eq:sim}) (gray line) and simulated measured
fixed-index flux of the detected bins (blue). Middle: Lomb--Scargle periodogram
of the detrended simulated light curve, with the recovered (red) and observed
(dashed gray) periods. Right: simulated photon index versus flux for the
selected bins in the peak (red) and trough (green) windows of the recovered
ephemeris, with $\Delta\Gamma$ and the residual offset of the realization.
The N2 realization uses the SSC Doppler exponent and the 4FGL-DR4 curvature.}
\label{fig:examples}
\end{figure*}

Figure~\ref{fig:examples} shows one realization of each hypothesis for
\sfive, drawn among those in which the recovered period lies within the
observed peak width. The input light curves differ only in the noise
realization and the epoch of the periodic component. The flux--index planes
show the difference between the hypotheses: under N0 the index does not
follow the flux, under N1 the peak-window bins sit above the relation defined
by the trough bins, and under N3 both windows follow the same relation.

\end{appendix}

\end{document}